\documentclass[a4paper,fleqn]{cas-sc}

\usepackage[authoryear]{natbib}
\usepackage{amsmath}
\usepackage{amsthm}
\usepackage{graphicx}
\usepackage{booktabs}
\usepackage{placeins}
\usepackage{xcolor}

\newtheorem{theorem}{Theorem}
\newtheorem{lemma}[theorem]{Lemma}

\newdefinition{definition}{Definition}
\newdefinition{remark}{Remark}

\hypersetup{
	colorlinks = true,
	urlcolor   = blue,
	citecolor  = blue,
	linkcolor  = blue, 
}

\graphicspath{{figures/}}

\def\tsc#1{\csdef{#1}{\textsc{\lowercase{#1}}\xspace}}
\tsc{WGM}
\tsc{QE}

\ExplSyntaxOn
\cs_gset:Npn \__first_footerline:
{ \group_begin: \small \sffamily \__short_authors: \group_end: }
\ExplSyntaxOff
\begin{document}

\title [mode = title]{An Auxiliary-Function-Based Method for High-Accuracy Geometric Reconstruction of Diffuse Interfaces in Compressible Three-Phase Flow}

\shortauthors{H. Xiong et al.}  

\author[1,2]{Hangfan Xiong}
\author[1,2]{Tianyang Qiao}
\author[1,2]{Hongyu Qu}
\author[1,2]{Zixi Zhao}
\author[1,2]{Wangxia Wu}
\cormark[1]
\ead{wuwx@bit.edu.cn}
\author[1,2]{Honghui Teng}
\cormark[2]
\ead{hhteng@bit.edu.cn}

\affiliation[1]{
	organization={School of Aerospace Engineering, Beijing Institute of Technology},
	city={Beijing},
	postcode={100081},
	country={China}
}

\affiliation[2]{
	organization={State Key Laboratory of Environment Characteristics and Effects for Near-space},
	city={Beijing},
	postcode={100081},
	country={China}
}

\cortext[1]{Corresponding author}
\cortext[2]{Corresponding author}

\begin{abstract}
	Accurate surface-tension modeling in compressible three-phase diffuse-interface flows requires reliable geometric reconstruction from cell-averaged volume fractions. However, when the interface thickness scales with the grid spacing, conventional differentiation schemes produce curvature errors that grow under mesh refinement, and overlapping transition layers obscure three-phase junctions. We develop a unified reconstruction method that fits local cubic polynomials to smooth auxiliary functions subject to nonlinear cell-integral volume-fraction constraints. Analytic differentiation of the reconstructed functions yields pairwise interface normals and curvatures, while three-phase junctions are located directly where the auxiliary functions coincide. For two-phase interfaces with uniformly $C^4$ bounded signed distance functions, we prove that the least-squares reconstruction achieves second-order cell-center curvature accuracy and that this rate is optimal for any algorithm relying solely on cell-averaged volume fractions. Circular-interface tests confirm second-order convergence, whereas direct and logit-transformed finite differences exhibit increasing errors under refinement. Away from junctions, a fast two-phase variant matches this second-order accuracy at substantially reduced computational cost. In a static three-phase benchmark, junction localization attains $\mathcal{O}(10^{-10})$ accuracy. Dynamic simulations of shock-induced bubble collapse and emulsion-droplet micro-explosion further demonstrate the method's capability to resolve large interface deformation, breakup, and topological changes.
\end{abstract}

\maketitle

\section{Introduction}\label{s1}

Compressible multiphase flows arise in a wide range of engineering and physical applications, including fuel injection \cite[]{ghiji2016numerical,zhang2019numerical}, bubble collapse \cite[]{johnsen2009numerical,bokman2023scaling,bokman2025planar}, and aerodynamic droplet breakup \cite[]{theofanousAerobreakupDisturbedSubsonic2007,theofanousAerobreakupNewtonianViscoelastic2011,raoSecondaryAtomizationDroplets}. High-fidelity numerical simulations are essential for elucidating the underlying physical mechanisms of these flows. Surface tension strongly influences interface morphology and evolution \cite[]{guildenbecherSecondaryAtomization2009a,popinetNumericalModelsSurface2018}, and its accurate numerical evaluation relies on precise interface normals and curvature \cite[]{popinetNumericalModelsSurface2018}. In three-phase systems, such as the formation and micro-explosion of emulsion droplets \cite[]{avulapatiExperimentalUnderstandingDynamics2019,zhangMistFormationMicroexplosion2023}, pairwise interfaces intersect at three-phase contact lines \cite[]{miksisMotionTripleJunction2001,liSatelliteFormationBubble2014}. Evaluating surface tension forces in such configurations necessitates reconstructing the local geometry of each pairwise interface and accurately locating their junctions.

Numerical interface modeling approaches are broadly classified into sharp-interface and diffuse-interface methods \cite[]{maltsevHighorderMethodsDiffuseinterface2022}. Sharp-interface methods, such as level-set \cite[]{osherLevelSetMethods2001,sethianEVELETHODSLUID2003} and PLIC-VOF schemes \cite[]{lopezImprovedPLICVOFMethod2005,yangAnalyticRelationsReconstructing2006,buresPiecewiseLinearInterfacecapturing2021}, treat interfaces as zero-thickness boundaries. Although they explicitly resolve interface position and shape, maintaining mass conservation and geometric accuracy becomes challenging during severe deformation, breakup, coalescence, or junction formation \cite[]{sethianEVELETHODSLUID2003}. By contrast, diffuse-interface methods represent each interface as a finite-thickness transition layer across which a phase indicator varies continuously \cite[]{andersonDIFFUSEINTERFACEMETHODSFLUID,saurelDiffuseinterfaceCapturingMethods2018}. This formulation naturally accommodates topological changes and phase junctions without explicit interface tracking \cite[]{kimPhaseFieldModeling2005,mirjaliliConservativeSecondOrder2024} and integrates seamlessly with conservative finite-volume schemes.

In diffuse-interface methods, geometric information is encoded in the phase indicator, typically the volume fraction $\alpha$ \cite[]{saurelModellingPhaseTransition2008,coralicFinitevolumeWENOScheme2014,hanEfficientRobustRelaxation2017}. For two-phase flows, direct differentiation yields the unit normal $\mathbf{n} = \nabla\alpha/\lvert\nabla\alpha\rvert$ and curvature $\kappa = \nabla\cdot\mathbf{n}$ \cite[]{garrickInterfaceCapturingScheme2017}. However, because $\alpha$ varies nonlinearly across the transition layer, discrete gradients are sensitive to grid resolution, and curvature estimates are even more susceptible to error due to second-order spatial differentiation \cite[]{vakiliNumericalEvaluationLocal2017}. While convolution smoothing, filtering \cite[]{cumminsEstimatingCurvatureVolume2005,garrickFinitevolumeHLLCbasedScheme2017}, and logit transformations of the volume fraction \cite[]{jainAccurateConservativePhasefield2022} mitigate these errors, higher-order finite differences still amplify discretization noise. Moreover, most existing techniques are restricted to two-phase interfaces and do not readily extend to multiple pairwise interfaces and their junctions.

In three-phase flows, distinguishing individual pairwise interfaces and locating their junction from discrete volume fractions are central challenges \cite[]{ruiz-gutierrezPhysicallyConsistentModelling2024}. Existing strategies construct pairwise normals from order parameters and their gradients \cite[]{garckeMultiPhaseFieldConcept1999} or from pairwise volume-fraction gradients \cite[]{mirjaliliConservativeSecondOrder2024}, while cross products of volume-fraction gradients have been used to characterize contact lines \cite[]{ruiz-gutierrezPhysicallyConsistentModelling2024}. In sharp-interface frameworks, junctions are located via geometric reconstruction, including PLIC-VOF \cite[]{pathakThreedimensionalVolumeoffluidMethod2016}, constrained optimization \cite[]{caboussatNumericalMethodInterface2008}, and multimaterial reconstruction using weighted Voronoi diagrams \cite[]{schofieldMaterialOrderindependentInterface2008,nonomuraSimpleInterfaceSharpening2014}. In diffuse-interface frameworks, however, overlapping transition layers near junctions obscure the exact intersection point, and direct differentiation of pairwise variables remains vulnerable to discretization error. Accurate reconstruction therefore requires exploiting the spatial distribution of the volume fractions across the entire junction neighborhood.

In this paper, we reconstruct diffuse-interface geometry by fitting local cubic polynomials to auxiliary functions that parameterize the phase volume fractions. The polynomial coefficients are determined by enforcing cell-integral volume-fraction constraints over a local stencil in a least-squares sense. To combine generality with efficiency, we employ a general Levenberg-Marquardt (LM) nonlinear least-squares reconstruction near three-phase junctions and a fast two-phase reconstruction (FAST) where only two phases are appreciably present. Analytical differentiation of the reconstructed polynomials provides pairwise normals and curvatures, and three-phase junctions are located directly where the auxiliary functions coincide.

\section{Governing equations}\label{s2}

We consider inviscid, compressible three-phase flow with pairwise surface tension. Including interface regularization and capillary forces, the governing equations read \cite[]{coralicFinitevolumeWENOScheme2014,jainConservativeDiffuseinterfaceMethod2020}
\begin{subequations}\label{eq1}
	\renewcommand{\theequation}{\theparentequation.\arabic{equation}}
	\begin{align}
		\dfrac{\partial(\alpha_k\rho_k)}{\partial t}+ \nabla\cdot(\alpha_k\rho_k\mathbf{u})&= \nabla\cdot(\rho_k\mathbf{J}_k),\quad k=1,2,3,\label{eq1.1}\\
		\dfrac{\partial(\rho\mathbf{u})}{\partial t}+ \nabla\cdot(\rho\mathbf{u}\otimes\mathbf{u}+p\mathbf{I})&= \nabla\cdot\left(\mathbf{u}\otimes\sum_{k=1}^{3}\rho_k\mathbf{J}_k\right)+ \mathbf{f}_{\sigma},\label{eq1.2}\\
		\dfrac{\partial E}{\partial t}+ \nabla\cdot\bigl[(E+p)\mathbf{u}\bigr]&= \nabla\cdot\left(\sum_{k=1}^{3}\rho_k e_k\mathbf{J}_k+ \dfrac{1}{2}\lvert\mathbf{u}\rvert^2\sum_{k=1}^{3}\rho_k\mathbf{J}_k\right)+ \mathbf{u}\cdot\mathbf{f}_{\sigma},\label{eq1.3}\\
		\dfrac{\partial \alpha_k}{\partial t}+ \mathbf{u}\cdot\nabla\alpha_k&= \nabla\cdot\mathbf{J}_k,\quad k=1,2,\label{eq1.4}
	\end{align}
\end{subequations}
where $k \in \{1, 2, 3\}$ indexes the phase, $\alpha_k$ and $\rho_k$ are the volume fraction and density of phase $k$, and $\rho = \alpha_1\rho_1 + \alpha_2\rho_2 + \alpha_3\rho_3$ is the mixture density. The volume fractions satisfy the saturation condition
\begin{equation}
	\alpha_1 + \alpha_2 + \alpha_3 = 1. \label{eq2}
\end{equation}
Here, $\mathbf{u}$ denotes the velocity vector, $p$ the pressure, $E$ the total energy per unit volume, and $e_k$ the specific internal energy of phase $k$. The system in Eq.~(\ref{eq1}) is closed by the stiffened-gas equation of state,
\begin{equation}
	\begin{aligned}
		e_k &= \dfrac{p+\gamma_k p_{\infty,k}}{\rho_k\left(\gamma_k-1\right)},\\
		\rho_k &= \dfrac{p+ p_{\infty,k}}{\left(\gamma_k-1\right)C_{v,k}T},
	\end{aligned}\label{eq3}
\end{equation}
where $\gamma_k$ is the specific heat ratio, $p_{\infty,k}$ is the reference pressure parameter, $C_{v,k}$ is the specific heat capacity at constant volume, and $T$ is the temperature.

To counter numerical diffusion, a three-phase interface regularization flux $\mathbf{J}_k$ is introduced \cite[]{mirjaliliConservativeSecondOrder2024},
\begin{equation}
	\mathbf{J}_k=\displaystyle\sum_{l=1,\,l\neq k}^{3}D_c\left[\alpha_l\nabla\alpha_k-\alpha_k\nabla\alpha_l-\dfrac{\alpha_k\alpha_l}{\varepsilon_{kl}}\mathbf{n}_{kl}\right],\label{eq4}
\end{equation}
where $D_c$ is the interface diffusion coefficient, $\varepsilon_{kl}$ is the thickness parameter of interface $kl$, and $\mathbf{n}_{kl}$ is its unit normal. Consistent conservative regularization fluxes are incorporated into the right-hand sides of Eqs.~(\ref{eq1.1})-(\ref{eq1.4}) to maintain compatibility among phase-mass, mixture-momentum, total-energy, and volume-fraction transport.

In the diffuse-interface formulation, surface tension enters the momentum equation as a continuum body force and contributes a corresponding work term to the energy equation \cite[]{ruiz-gutierrezPhysicallyConsistentModelling2024},
\begin{equation}
	\mathbf{f}_\sigma = -\displaystyle\sum_{(k,l)\in\{(1,2),(2,3),(3,1)\}}\sigma_{kl}\kappa_{kl}\left(\alpha_l\nabla\alpha_k-\alpha_k\nabla\alpha_l\right),\label{eq5}
\end{equation}
where $\sigma_{kl} = \sigma_{lk}$ is the surface tension coefficient between phases $k$ and $l$, and $\kappa_{kl}$ is the signed curvature of interface $kl$. The pairwise volume-fraction gradients distribute the capillary force smoothly across the diffuse transition layer. To make the equilibrium diffuse-interface profiles compatible with Neumann's force balance at three-phase junction, \citet{mirjaliliConservativeSecondOrder2024} suggested the pairwise interface thicknesses should satisfy
\begin{equation}
	\sigma_{12}\varepsilon_{12}=\sigma_{23}\varepsilon_{23}=\sigma_{31}\varepsilon_{31}.\label{eq5.1}
\end{equation}

Eq.~(\ref{eq1}) is discretized on a Cartesian grid using a cell-centered finite-volume method. Denoting the cell-averaged state in cell $\Omega_{ij}$ by $\overline{\mathbf{U}}_{ij}$, the semidiscrete equations take the form
\begin{equation}
	\dfrac{\mathrm{d}\overline{\mathbf{U}}_{ij}}{\mathrm{d}t} = -\dfrac{1}{A_{\Omega}}\displaystyle\sum_{\iota\in\partial\Omega_{ij}}\left|\iota\right|\left(\widehat{\mathbf{F}}_\iota-\widehat{\mathbf{G}}_\iota\right)+\overline{\mathbf{S}}_{ij},\label{eq6}
\end{equation}
where $A_{\Omega}$ is the area of $\Omega_{ij}$, $\iota$ indexes its faces, and $|\iota|$ is the length of face $\iota$. The numerical convective and interface regularization fluxes across face $\iota$ are denoted by $\widehat{\mathbf{F}}_\iota$ and $\widehat{\mathbf{G}}_\iota$, respectively, while $\overline{\mathbf{S}}_{ij}$ contains the cell-averaged surface tension and nonconservative volume-fraction advection terms. The cell-averaged curvature used in the surface tension force is defined as
\begin{equation}
	\overline{\kappa}_{kl,ij} = \dfrac{1}{A_{\Omega}}\displaystyle\int_{\Omega_{ij}}\kappa_{kl}\,\mathrm{d}A.\label{eq7}
\end{equation}

Face states are reconstructed using WENO scheme \cite[]{titarev2004finite}, and convective fluxes are computed with the Harten-Lax-van Leer-Contact Riemann solver \cite[]{garrickFinitevolumeHLLCbasedScheme2017}. Central differences are employed for the interface regularization fluxes, and time integration is performed with a third-order TVD Runge-Kutta scheme \cite[]{gottlieb1998total}. The time step is set to $\Delta t=\min\!\left(\Delta t_{\mathrm{cfl}},
\Delta t_{\mathrm{reg}},\Delta t_\sigma\right)$ \cite[]{denner2015numerical, mirjalili2020conservative}, where
\begin{equation}
	\begin{aligned}
		\Delta t_{\mathrm{cfl}} &= C_{\mathrm{cfl}}\dfrac{1}{\dfrac{\max\left(\left|u\right|+c\right)}{\Delta x}+\dfrac{\max\left(\left|v\right|+c\right)}{\Delta y}},\\
		\Delta t_{\mathrm{reg}} &=C_{\mathrm{reg}}\min\left[\dfrac{1}{2\left(\Delta x^{-2} + \Delta y^{-2}\right)},\min\left(\Delta x,\Delta y\right)\min{\left(\varepsilon_{kl}\right)}\right]/D_c,\\
		\Delta t_{\sigma} &= C_\sigma\sqrt{\dfrac{\rho_{\min}\min\left(\Delta x,\Delta y\right)^3}{2\pi\left(\sigma_{12}+\sigma_{23}+\sigma_{31}\right)}},\label{eq7.1}		
	\end{aligned}
\end{equation}
where $c$ is the local mixture sound speed, and $\rho_{\min}$ is the minimum mixture density over all grid cells. In this work, we use $C_{\mathrm{cfl}}=0.7$, $C_{\mathrm{reg}}=0.2$, and $C_\sigma=0.2$.

\section{Three-phase interface reconstruction}\label{s3}

The regularization flux in Eq.~(\ref{eq4}) and the surface tension force in Eq.~(\ref{eq5}) rely on accurate evaluations of the local interface normal $\mathbf{n}_{kl}$ and curvature $\kappa_{kl}$. We reconstruct these geometric quantities from the spatial distribution of discrete volume fractions in both two-phase regions and three-phase junction neighborhoods.

\subsection{Interface geometry from auxiliary functions}\label{s3.1}

\begin{figure}[pos=!ht]
	\centering
	\includegraphics[scale=1.0]{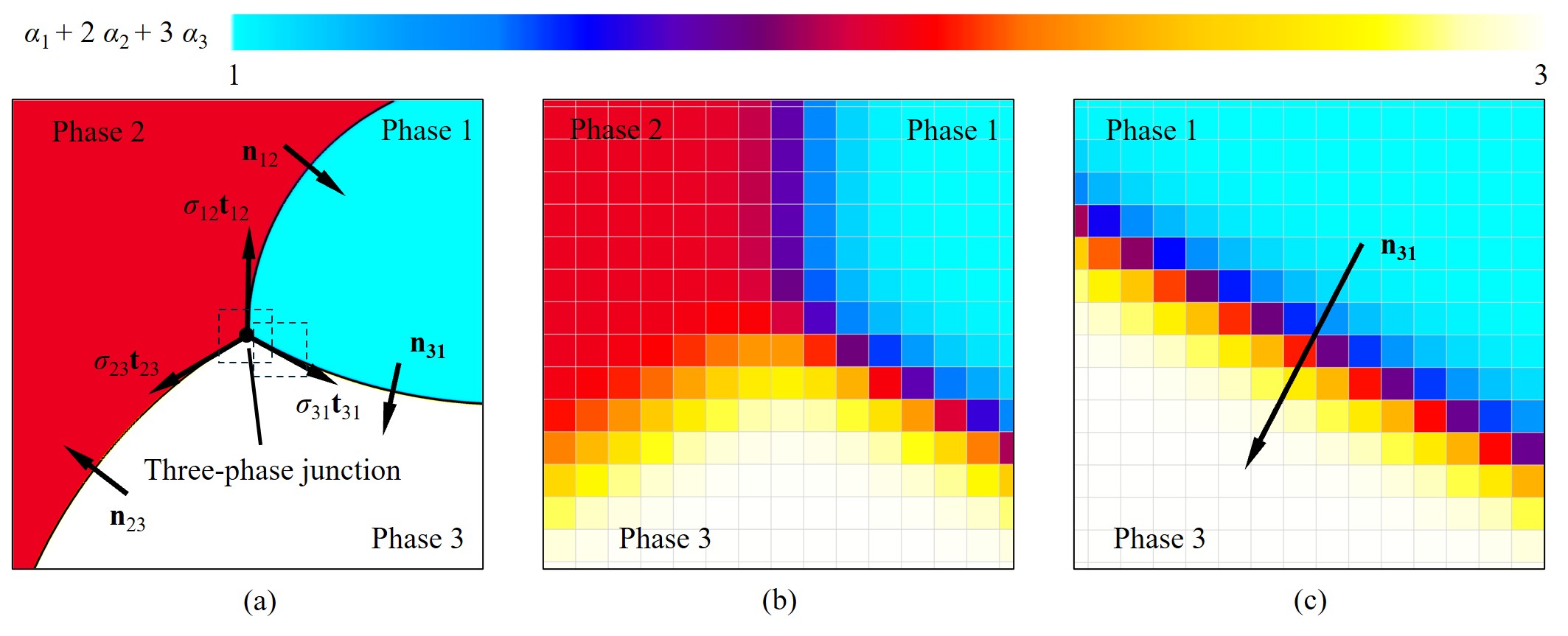}
	\caption{(a) Schematic of the volume fraction distribution for a three-phase diffuse interface. The blue, red, and white regions represent phases 1, 2, and 3, respectively. Pairwise interfaces exist between each pair of phases and meet at the three-phase junction. The volume fraction distributions at the three-phase junction and interface 31 are shown in (b) and (c), respectively.} 
	\label{fig1}
\end{figure}

In sharp-interface methods, each interface is treated as a zero-thickness surface, whereas in diffuse-interface methods it is replaced by a continuous transition of the phase volume fractions. Figure~\ref{fig1} illustrates a representative volume fraction distribution containing a three-phase mixing region. In pure-phase regions away from the interfaces, the corresponding phase volume fraction equals unity. Each pair of phases forms a pairwise interface with unit normal $\mathbf{n}_{kl}$ directed from phase $l$ to phase $k$, and the three pairwise interfaces meet at a three-phase junction (figure~\ref{fig1}(a)). Figures~\ref{fig1}(b) and (c) show the volume fraction distributions at the three-phase junction and across interface 31, respectively. At the junction, the intersecting interfaces form a three-phase mixing zone whose extent is comparable to the interface thickness (figure~\ref{fig1}(b)). Away from this region, the volume fractions transition smoothly along the interface normal across the two-phase interface (figure~\ref{fig1}(c)).

At static equilibrium, neglecting line tension and external forces, the capillary forces at the contact line satisfy the Neumann balance \cite[]{miksisMotionTripleJunction2001},
\begin{equation}
	\sigma_{12}\mathbf{t}_{12}+\sigma_{23}\mathbf{t}_{23}+\sigma_{31}\mathbf{t}_{31}=\mathbf{0}, \label{eq8}
\end{equation}
where $\mathbf{t}_{kl}$ is the unit tangent vector to interface $kl$ directed away from the junction. Reconstructing a three-phase configuration therefore requires both the local geometry of each pairwise interface and the exact location of their intersection.

When diffusion and compression in the regularization flux balance locally, the multiphase volume fractions follow the equilibrium distribution \cite[]{mirjaliliConservativeSecondOrder2024}
\begin{equation}
	\dfrac{\alpha_k}{\alpha_l} = \exp\left(\dfrac{\varphi_{kl}}{\varepsilon_{kl}}\right), \label{eq9}
\end{equation}
where $\varphi_{kl}$ is the signed distance to interface $kl$. We introduce an auxiliary function $Q_k$ for each phase $k$ such that
\begin{equation}
	\dfrac{\alpha_k}{\alpha_l}= \exp\left[2\left(Q_k-Q_l\right)\right], \label{eq10}
\end{equation}
which, combined with the saturation condition in Eq.~(\ref{eq2}), yields
\begin{equation}
	\alpha_k = \dfrac{\exp\left(2Q_k\right)}{\displaystyle\sum_{l=1}^{3}\exp\left(2Q_l\right)}. \label{eq11}
\end{equation}

Because $\alpha_k$ depends only on pairwise differences of $Q_k$, one phase can be chosen arbitrarily as a reference. Setting $Q_3 = 0$ gives
\begin{equation}
	\begin{aligned}
		\alpha_1 &= \dfrac{e^{2Q_1}}{e^{2Q_1}+e^{2Q_2}+1},\\
		\alpha_2 &= \dfrac{e^{2Q_2}}{e^{2Q_1}+e^{2Q_2}+1},\\
		\alpha_3 &= \dfrac{1}{e^{2Q_1}+e^{2Q_2}+1}.
	\end{aligned} \label{eq12}
\end{equation}
As the third-phase volume fraction vanishes, Eq.~(\ref{eq12}) reduces to the standard two-phase hyperbolic-tangent profile,
\begin{equation}
	\alpha_1=\dfrac{1}{2}\left[1+\tanh\left(Q_1-Q_2\right)\right]. \label{eq13}
\end{equation}

The pairwise interface normal and curvature are then expressed directly in terms of the auxiliary functions as
\begin{equation}
	\mathbf{n}_{kl}=\dfrac{\nabla\left(Q_k-Q_l\right)}{\left|\nabla\left(Q_k-Q_l\right)\right|},\qquad\kappa_{kl}=\nabla\cdot\mathbf{n}_{kl}.\label{eq14}
\end{equation}
Equivalently, the unit normal can be written in terms of volume-fraction gradients \cite[]{ruiz-gutierrezPhysicallyConsistentModelling2024},
\begin{equation}
	\mathbf{n}_{kl}= \dfrac{\alpha_l\nabla\alpha_k-\alpha_k\nabla\alpha_l}{\left|\alpha_l\nabla\alpha_k-\alpha_k\nabla\alpha_l\right|}. \label{eq15}
\end{equation}

\subsection{High-order reconstruction from volume-fraction constraints}\label{s3.2}

At local equilibrium, the pairwise difference $Q_k - Q_l$ is proportional to the signed distance $\varphi_{kl}$. Consequently, $Q_k - Q_l$ varies nearly linearly across a locally planar interface, even though $\alpha_k$ varies nonlinearly across the transition layer. This smoothness motivates approximating the auxiliary functions locally by polynomials.

Because normals and curvatures require first and second spatial derivatives, respectively, we employ complete cubic polynomials in each mixed-phase cell $\Omega_{ij}$ to resolve curved interfaces at a manageable computational cost. For the two-phase error analysis in Appendix \ref{appA}, we assume that the signed distance function has a uniform $C^4$ bound in a fixed-width neighborhood of the interface. In two dimensions, local dimensionless coordinates centered on $\Omega_{ij}$ are defined as
\begin{equation}
	\xi=\dfrac{x-x_i}{\Delta x},\qquad\eta=\dfrac{y-y_j}{\Delta y}. \label{eq16}
\end{equation}
The cubic polynomial approximation of $Q_k$ takes the form
\begin{equation}
	Q_k\left(\xi,\eta\right)= \displaystyle\sum_{m+n\le 3} c_{mn,k}\dfrac{\xi^m\eta^n}{m!n!}, \label{eq17}
\end{equation}
whose coefficients are determined over a $5 \times 5$ reconstruction stencil $S$ centered on $\Omega_{ij}$,
\begin{equation}
	S=\left\{\Omega_{i+r,j+s}\;\middle|\;r,s=-2,-1,0,1,2\right\}. \label{eq18}
\end{equation}
For any cell $L = \Omega_{i+r,j+s} \in S$, the reconstructed cell-averaged volume fraction is
\begin{equation}
	\widehat{\alpha}_{k,L}=\dfrac{1}{A_L}\displaystyle\iint_L\dfrac{\exp\left(2Q_k\right)}{\displaystyle\sum_{l=1}^{3}\exp\left(2Q_l\right)}\,\mathrm{d}A, \label{eq19}
\end{equation}
where $A_L$ is the area of cell $L$.

Ideally, the reconstructed functions satisfy the cell-average volume-fraction constraint in every stencil cell,
\begin{equation}
	\widehat{\alpha}_{k,L}=\overline{\alpha}_{k,L}, \label{eq20}
\end{equation}
where $\overline{\alpha}_{k,L}$ is the given cell-averaged volume fraction in $L$. In the three-phase case, Eqs.~(\ref{eq19}) and (\ref{eq20}) impose 50 independent constraints on 20 unknown coefficients, forming an overdetermined nonlinear system (the two-phase case is similarly overdetermined). Because a local cubic polynomial cannot in general satisfy all constraints exactly, we determine the coefficients $c_{mn,k}$ by minimizing the weighted sum of squared residuals,
\begin{equation}
	R=\dfrac{1}{2}\displaystyle\sum_{L\in S}\omega_L\displaystyle\sum_{k=1}^{3}\left(\widehat{\alpha}_{k,L}-\overline{\alpha}_{k,L}\right)^2, \label{eq21}
\end{equation}
where $\omega_L$ is the weight assigned to cell $L$.

\subsection{General reconstruction by nonlinear least squares}\label{s3.3}

The general reconstruction minimizes Eq.~(\ref{eq21}) iteratively over all polynomial coefficients in Eq.~(\ref{eq17}) and applies seamlessly to both two-phase interfaces and three-phase junctions.

\subsubsection{Nonlinear least-squares formulation}\label{s3.3.1}

The cell integrals in Eq.~(\ref{eq19}) are evaluated using Gauss-Legendre quadrature,
\begin{equation}
	\widehat{\alpha}_{k,L}\approx\displaystyle\sum_{g=1}^{N_G}\omega_g\dfrac{\exp\left[2Q_k\left(\mathbf{x}_{L,g}\right)\right]}{\displaystyle\sum_{l=1}^{3}\exp\left[2Q_l\left(\mathbf{x}_{L,g}\right)\right]}, \label{eq22}
\end{equation}
where $N_G$ is the number of quadrature points per cell, $\mathbf{x}_{L,g}$ is the location of point $g$ in cell $L$, and $\omega_g$ is its normalized weight.

The volume-fraction residual vector in cell $L$ is
\begin{equation}
	\mathbf{R}_L=\left[\widehat{\alpha}_{1,L}-\overline{\alpha}_{1,L}\quad\widehat{\alpha}_{2,L}-\overline{\alpha}_{2,L}\quad\widehat{\alpha}_{3,L}-\overline{\alpha}_{3,L}\right]^{\mathrm{T}}. \label{eq23}
\end{equation}
Because both the given and reconstructed volume fractions sum to unity, the residuals satisfy
\begin{equation}
	R_{1,L}+R_{2,L}+R_{3,L}=0, \label{eq24}
\end{equation}
leaving only two independent components per cell. We therefore introduce the reduced residual vector
\begin{equation}
	\widetilde{\mathbf{R}}_L=\mathbf{T}\mathbf{R}_L,
	\qquad
	\mathbf{T}=\left[
	\begin{matrix}
		\dfrac{1}{\sqrt{2}} & -\dfrac{1}{\sqrt{2}} & 0\\
		\dfrac{1}{\sqrt{6}} & \dfrac{1}{\sqrt{6}} & -\dfrac{2}{\sqrt{6}}
	\end{matrix}
	\right], \label{eq25}
\end{equation}
which satisfies $\|\widetilde{\mathbf{R}}_L\|_2^2 = \|\mathbf{R}_L\|_2^2$ and thus preserves the least-squares objective. Stacking the reduced residuals over all 25 stencil cells yields the full residual vector
\begin{equation}
	\mathbf{R}=\left(
	\widetilde{R}_{1,1}\quad\cdots\quad\widetilde{R}_{1,25}\quad
	\widetilde{R}_{2,1}\quad\cdots\quad\widetilde{R}_{2,25}
	\right)^{\mathrm{T}}. \label{eq26}
\end{equation}

The polynomial coefficient vector for phase $k$ is ordered as
\begin{equation}
	\mathbf{c}_k=\left(
	c_{00,k}\quad c_{10,k}\quad c_{01,k}\quad c_{20,k}\quad c_{11,k}\quad
	c_{02,k}\quad c_{30,k}\quad c_{21,k}\quad c_{12,k}\quad c_{03,k}
	\right)^{\mathrm{T}}, \label{eq27}
\end{equation}
and stacking $\mathbf{c}_1$ and $\mathbf{c}_2$ (with $Q_3 = 0$) gives the full unknown vector
\begin{equation}
	\mathbf{c}=\left(
	\begin{matrix}
		\mathbf{c}_1\\
		\mathbf{c}_2
	\end{matrix}
	\right). \label{eq28}
\end{equation}
Defining the residual weight matrix
\begin{equation}
	\mathbf{W}=\mathbf{I}_2\otimes\operatorname{diag}\left(\omega_1\quad\omega_2\quad\cdots\quad\omega_{25}\right), \label{eq29}
\end{equation}
the minimization problem in Eq.~(\ref{eq21}) is rewritten as
\begin{equation}
	\mathbf{c}^{*}=\underset{\mathbf{c}}{\operatorname{arg\,min}}\,\dfrac{1}{2}\mathbf{R}^{\mathrm{T}}\left(\mathbf{c}\right)\mathbf{W}\mathbf{R}\left(\mathbf{c}\right). \label{eq30}
\end{equation}

We solve Eq.~(\ref{eq30}) iteratively. At iteration $h$, linearizing $\mathbf{R}(\mathbf{c})$ about the current iterate $\mathbf{c}^h$ gives
\begin{equation}
	\mathbf{R}\left(\mathbf{c}^{h}+\Delta\mathbf{c}\right)\approx \mathbf{R}^{h}+\mathbf{J}^{h}\Delta\mathbf{c}, \label{eq31}
\end{equation}
where $\mathbf{R}^h = \mathbf{R}(\mathbf{c}^h)$ and the Jacobian $\mathbf{J} = \partial\mathbf{R}/\partial\mathbf{c}$ has entries
\begin{equation}
	\mathbf{J}=\left[\dfrac{\partial\widetilde{R}_{a,L}}{\partial c_{mn,l}}\right],\quad
	\dfrac{\partial\widetilde{R}_{a,L}}{\partial c_{mn,l}}
	\approx 2\displaystyle\sum_{g=1}^{N_G}\omega_g\,\alpha_l^Q\left(\mathbf{x}_{L,g}\right)
	\cdot\left[T_{al}-\displaystyle\sum_{k=1}^{3}T_{ak}\alpha_k^{Q}\left(\mathbf{x}_{L,g}\right)\right]
	\cdot\dfrac{\xi\left(\mathbf{x}_{L,g}\right)^m
		\cdot\eta\left(\mathbf{x}_{L,g}\right)^n}{m!n!},\label{eq32}
\end{equation}
with $\alpha_k^Q(\mathbf{x}_{L,g})$ denoting the volume fraction of phase $k$ evaluated at Gauss point $\mathbf{x}_{L,g}$ via Eq.~(\ref{eq11}).

Because complex interface geometries and near-pure cells can render $\mathbf{J}$ ill-conditioned, we compute the increment $\Delta\mathbf{c}^h$ using Levenberg-Marquardt damping \cite[]{levenbergMethodSolutionCertain1944,marquardtAlgorithmLeastsquaresEstimation1963},
\begin{equation}
	\left[\left(\mathbf{J}^h\right)^{\mathrm{T}}\mathbf{W}\mathbf{J}^{h}+\lambda^{h}\mathbf{D}^{h}\right]\Delta\mathbf{c}^{h}=-\left(\mathbf{J}^{h}\right)^{\mathrm{T}}\mathbf{W}\mathbf{R}^{h}, \label{eq33}
\end{equation}
where $\lambda^h$ is the damping parameter and $\mathbf{D}^h$ is a diagonal scaling matrix. To account for differing residual sensitivities across polynomial degrees, the columns of $\mathbf{J}^h$ are scaled by their Euclidean norms,
\begin{equation}
	\mathbf{H}^{h}=\operatorname{diag}\left(s_1^h,s_2^h,\ldots,s_{20}^h\right), \label{eq34}
\end{equation}
where
\begin{equation}
	s_j^{h}=\max\left(\sqrt{\displaystyle\sum_{i=1}^{50}\left(J_{ij}^{h}\right)^2},\,10^{-14}\right). \label{eq35}
\end{equation}
Assigning equal weights to all residuals ($\mathbf{W} = \mathbf{I}_{50}$) and setting
\begin{equation}
	\mathbf{D}^{h}=\left(\mathbf{H}^{h}\right)^2, \label{eq36}
\end{equation}
we define the scaled Jacobian and scaled increment as
\begin{equation}
	\mathbf{J}_{H}^{h}=\mathbf{J}^{h}\left(\mathbf{H}^{h}\right)^{-1},\qquad\mathbf{z}^{h}=\mathbf{H}^{h}\Delta\mathbf{c}. \label{eq37}
\end{equation}
Eq.~(\ref{eq33}) is then solved via the equivalent augmented linear least-squares problem,
\begin{equation}
	\mathbf{z}^{h}=\underset{\mathbf{z}}{\operatorname{arg\,min}}\,
	\left\|
	\left[
	\begin{matrix}
		\mathbf{J}_{H}^{h}\\
		\sqrt{\lambda^{h}}\mathbf{I}
	\end{matrix}
	\right]\mathbf{z}
	+\left[
	\begin{matrix}
		\mathbf{R}^{h}\\
		\mathbf{0}
	\end{matrix}
	\right]
	\right\|_{2}^{2}, \label{eq38}
\end{equation}
from which the increment in the original coordinates is recovered as
\begin{equation}
	\Delta\mathbf{c}=\left(\mathbf{H}^{h}\right)^{-1}\mathbf{z}^{h}. \label{eq39}
\end{equation}

\subsubsection{Adaptive damping}\label{s3.3.2}

To stabilize convergence when the local linearization is inaccurate, we adopt an adaptive damping strategy \cite[]{nielsenDAMPINGPARAMETERMARQUARDTS} with an initial damping parameter $\lambda_0 = 10^{-3}$. The gain ratio, which compares the actual reduction in the objective $\mathcal{F}(\mathbf{c}) = \frac{1}{2}\mathbf{R}(\mathbf{c})^{\mathrm{T}}\mathbf{W}\mathbf{R}(\mathbf{c})$ to the linearized prediction, is defined as
\begin{equation}
	\rho^{h}=\dfrac{\mathcal{F}\left(\mathbf{c}^{h}\right)-\mathcal{F}\left(\mathbf{c}^{h}+\Delta\mathbf{c}\right)}{\dfrac{1}{2}\left(\mathbf{z}^{h}\right)^{\mathrm{T}}\left[\lambda^{h}\mathbf{z}^{h}-\left(\mathbf{J}_H^{h}\right)^{\mathrm{T}}\mathbf{R}^{h}\right]}. \label{eq40}
\end{equation}
A trial step is accepted if $\mathcal{F}(\mathbf{c}^h + \Delta\mathbf{c})$ is finite, the predicted decrease is positive, and $\rho^h > 0$, in which case the coefficients are updated as
\begin{equation}
	\mathbf{c}^{h+1}=\mathbf{c}^{h}+\Delta\mathbf{c}. \label{eq41}
\end{equation}
Otherwise, the damping parameter is increased and the step is recomputed following \cite{nielsenDAMPINGPARAMETERMARQUARDTS}.

\subsubsection{Initialization of the polynomial coefficients}\label{s3.3.3}

To facilitate convergence of the nonlinear least-squares solver, a two-stage initialization procedure is employed. With $Q_3=0$, the constant coefficients are initialized from the cell-averaged volume fractions in the target cell $\Omega_{ij}$ using Eq.~(\ref{eq10}),
\begin{equation}
	c_{00,k}^{0}
	=\dfrac{1}{2}\ln\left[
	\dfrac{\max\left(\overline{\alpha}_{k,\Omega},\delta_\alpha\right)}
	{\max\left(\overline{\alpha}_{3,\Omega},\delta_\alpha\right)}
	\right],\qquad k=1,2,
	\label{eq43}
\end{equation}
where $\delta_\alpha=10^{-12}$ prevents logarithmic singularities in near-pure cells. All nonconstant coefficients are initially set to zero. The LM solver first minimizes the cell-integral least-squares objective using linear polynomials. The resulting coefficients are then used to initialize the full cubic reconstruction, with the quadratic and cubic coefficients set to zero.

\subsubsection{Convergence criteria}\label{s3.3.4}

Iteration terminates at step $h$ when either the residual norm or the scaled gradient norm satisfies
\begin{equation}
	\left\|\mathbf{R}^{h}\right\|_{\infty}\le\varepsilon_r\quad\text{or}\quad\left\|\left(\mathbf{J}_H^h\right)^{\mathrm{T}}\mathbf{R}^{h}\right\|_{\infty}\le \varepsilon_g+\varepsilon_{\mathrm{rel}}\left\|\mathbf{R}^{h}\right\|_{2}, \label{eq46}
\end{equation}
with tolerances set to $\varepsilon_r = \varepsilon_g = \varepsilon_{\mathrm{rel}} = 10^{-10}$.

Each LM iteration evaluates volume fractions and their derivatives at all stencil quadrature points and solves a dense linear least-squares problem. Away from three-phase junctions, however, the interface is effectively two-phase, enabling a significantly less expensive reconstruction.

\subsection{Fast two-phase interface reconstruction}\label{s3.4}

Two-phase interfaces comprise the vast majority of the interfacial region away from triple junctions (figure~\ref{fig1}(c)). Building on hyperbolic-tangent interface reconstruction methods \cite[]{iiInterfaceCapturingMethod2012,xieEfficientAccurateInterface2017,qianCoupledTHINCLevel2018}, the FAST method uses a locally planar model to invert the discrete volume fractions for the auxiliary function at each stencil cell center, followed by a linear least-squares cubic fit to those center values.

\subsubsection{Auxiliary function for a locally planar interface}\label{s3.4.1}

Consider a target cell $\Omega_{ij}$ containing interface $kl$ and a negligible fraction of the third phase. Defining the normalized pairwise volume fraction
\begin{equation}
	\beta_{kl}=\dfrac{\alpha_k}{\alpha_k+\alpha_l}, \label{eq47}
\end{equation}
and denoting $\beta = \beta_{kl}$ and $Q = Q_k - Q_l$, Eq.~(\ref{eq13}) reduces to
\begin{equation}
	\beta=\dfrac{1}{2}\left(1+\tanh Q\right). \label{eq48}
\end{equation}

Approximating the interface within the target cell as a straight line with unit normal $(n_{x,\Omega}, n_{y,\Omega})$, the local auxiliary function is written as
\begin{equation}
	Q_{\Omega}^{p}\left(\xi,\eta\right)=C_{\Omega}+\dfrac{\Delta x}{2\varepsilon}n_{x,\Omega}\xi+\dfrac{\Delta y}{2\varepsilon}n_{y,\Omega}\eta, \label{eq49}
\end{equation}
where $C_\Omega$ is the unknown cell-center value, $\varepsilon$ is the interface thickness parameter, and $(\xi,\eta)$ are the local coordinates from Section~\ref{s3.2}. The initial normal is estimated from the discrete volume-fraction gradient,
\begin{equation}
	\mathbf{n}_{\Omega}^{0}=\dfrac{\nabla \bar{\beta}_\Omega}{\left|\nabla \bar{\beta}_\Omega\right|},\label{eq50}
\end{equation}
where $\bar{\beta}_\Omega$ denotes the cell-averaged normalized volume fraction. Introducing the dimensionless slopes
\begin{equation}
	a_{\Omega}=\dfrac{\Delta x}{2\varepsilon}n_{x,\Omega},\qquad b_{\Omega}=\dfrac{\Delta y}{2\varepsilon}n_{y,\Omega}, \label{eq51}
\end{equation}
the cell-average volume-fraction constraint requires
\begin{equation}
	F_{\Omega}\left(C_{\Omega}\right)=\displaystyle\int_{-1/2}^{1/2}
	\displaystyle\int_{-1/2}^{1/2}\dfrac{1+\tanh\left(C_{\Omega}+a_{\Omega}\xi+b_{\Omega}\eta\right)}{2}\,\mathrm{d}\xi\,\mathrm{d}\eta-\bar{\beta}_{\Omega}=0. \label{eq52}
\end{equation}
For a prescribed normal and thickness, Eq.~(\ref{eq52}) is a scalar nonlinear equation for $C_\Omega$. Since its derivative is strictly positive,
\begin{equation}
	F_{\Omega}'\left(C_{\Omega}\right)=\dfrac{1}{2}\displaystyle\int_{-1/2}^{1/2}\displaystyle\int_{-1/2}^{1/2}\operatorname{sech}^{2}\left(Q_{\Omega}^{p}\right)\,\mathrm{d}\xi\,\mathrm{d}\eta > 0, \label{eq53}
\end{equation}
Eq.~(\ref{eq52}) admits a unique solution for $0 < \bar{\beta}_\Omega < 1$, which is obtained via a bracketed Newton iteration,
\begin{equation}
	C_{\Omega}^{h+1}=C_{\Omega}^{h}-\dfrac{F_{\Omega}\left(C_{\Omega}^{h}\right)}{F_{\Omega}'\left(C_{\Omega}^{h}\right)}.\label{eq54}
\end{equation}

\subsubsection{Semi-analytic integration along the dominant direction}\label{s3.4.2}

To accelerate the scalar inversion, we integrate Eq.~(\ref{eq52}) analytically along the coordinate direction of steeper variation and apply Gaussian quadrature in the transverse direction. Defining the dominant and transverse slopes
\begin{equation}
	\theta_{\parallel}=\max\left(\left|a_{\Omega}\right|,\left|b_{\Omega}\right|\right),\qquad\theta_{\perp}=\min\left(\left|a_{\Omega}\right|,\left|b_{\Omega}\right|\right), \label{eq55}
\end{equation}
and assuming $\theta_\parallel = |a_\Omega|$ without loss of generality, analytical integration along $\xi$ yields
\begin{equation}
	F_{\Omega}\left(C_{\Omega}\right)=\dfrac{1}{2}-\bar{\beta}_{\Omega}+\dfrac{1}{2\theta_{\parallel}}
	\displaystyle\int_{-1/2}^{1/2}
	\ln\left[
	\dfrac{\cosh\left(C_{\Omega}+\theta_{\perp}\eta+\dfrac{\theta_{\parallel}}{2}\right)}
	{\cosh\left(C_{\Omega}+\theta_{\perp}\eta-\dfrac{\theta_{\parallel}}{2}\right)}
	\right]\,\mathrm{d}\eta. \label{eq56}
\end{equation}
The remaining one-dimensional integral is evaluated by Gaussian quadrature,
\begin{equation}
	F_{\Omega}\left(C_{\Omega}\right)\approx \dfrac{1}{2}-\bar{\beta}_{\Omega}
	+\dfrac{1}{2\theta_{\parallel}}\displaystyle\sum_{g=1}^{N_G}\omega_g
	\ln\left[\dfrac{\cosh\left(C_{\Omega}+\theta_{\perp}\eta_g+\dfrac{\theta_{\parallel}}{2}\right)}
	{\cosh\left(C_{\Omega}+\theta_{\perp}\eta_g-\dfrac{\theta_{\parallel}}{2}\right)}
	\right], \label{eq57}
\end{equation}
where $\eta_g$ is the dimensionless transverse coordinate of Gauss point $g$. This semi-analytic reduction avoids repeated two-dimensional quadratures during the Newton iterations.

\subsubsection{High-order reconstruction from cell-center values}\label{s3.4.3}

Using the $5 \times 5$ stencil of Section~\ref{s3.2}, we compute the cell-center value $C_L$ for each stencil cell $L$ via Section~\ref{s3.4.2} and reconstruct the auxiliary function in the target cell as
\begin{equation}
	Q_{\Omega}\left(\xi,\eta\right)=C_{\Omega}+\displaystyle\sum_{1\le m+n\le 3}c_{mn}\dfrac{\xi^{m}\eta^{n}}{m!n!}. \label{eq58}
\end{equation}
The nonconstant coefficients are obtained by minimizing the weighted squared error at the surrounding stencil cell centers,
\begin{equation}
	\mathbf{c}^{*}=\underset{\mathbf{c}}{\operatorname{arg\,min}}\,
	\displaystyle\sum_{L\in S\setminus\{\Omega\}}\omega_L
	\left[
	C_{\Omega}+\displaystyle\sum_{1\le m+n\le 3}
	c_{mn}\dfrac{\xi_L^{m}\eta_L^{n}}{m!n!}-C_L
	\right]^2. \label{eq59}
\end{equation}
Because the constant term is fixed at $C_\Omega$, the target cell is excluded from the summation, and Eq.~(\ref{eq59}) reduces to a linear least-squares problem.

\subsubsection{Iterative refinement of the interface normal}\label{s3.4.4}

Because the initial normal $\mathbf{n}_\Omega^0$ from discrete gradients contains spatial discretization error, we refine it iteratively using the analytical gradient of the reconstructed cubic polynomial. At iteration $h$, after inverting for $C_L$ and solving Eq.~(\ref{eq59}) using $\mathbf{n}_\Omega^h$, the updated normal estimate is
\begin{equation}
	\widehat{\mathbf{n}}_{\Omega}^{h+1}=\dfrac{\left(\dfrac{c_{10}^{h}}{\Delta x},\,\dfrac{c_{01}^{h}}{\Delta y}\right)^{\mathrm{T}}
	}{\sqrt{\left(\dfrac{c_{10}^{h}}{\Delta x}\right)^2+\left(\dfrac{c_{01}^{h}}{\Delta y}\right)^2}
	}. \label{eq60}
\end{equation}
To ensure stability, the normal is updated with under-relaxation,
\begin{equation}
	\mathbf{n}_{\Omega}^{h+1}=\dfrac{\left(1-\theta_r\right)\mathbf{n}_{\Omega}^{h}+\theta_r\widehat{\mathbf{n}}_{\Omega}^{h+1}
	}{\left|\left(1-\theta_r\right)\mathbf{n}_{\Omega}^{h}+\theta_r\widehat{\mathbf{n}}_{\Omega}^{h+1}\right|
	}, \label{eq61}
\end{equation}
where $0 < \theta_r \leq 1$ is the relaxation factor.

\subsubsection{Correction of the reconstructed cell-average volume fraction}\label{s3.4.5}

Although the locally planar model satisfies the cell-average volume-fraction constraint, fitting the cubic polynomial to discrete center values alters the profile within $\Omega$, generally violating exact volume conservation,
\begin{equation}
	\dfrac{1}{A_{\Omega}}\displaystyle\iint_{\Omega}\dfrac{1}{2}\left[1+\tanh Q_{\Omega}\right]\,\mathrm{d}A\ne\bar{\beta}_{\Omega}. \label{eq62}
\end{equation}
To restore conservation, we adjust the constant term $c_{00}^*$ to satisfy
\begin{equation}
	\dfrac{1}{A_{\Omega}}\displaystyle\iint_{\Omega}\dfrac{1}{2}\left[1+\tanh\left(c_{00}^{*}+\displaystyle\sum_{1\le m+n\le 3}c_{mn}\dfrac{\xi^m\eta^n}{m!n!}\right)\right]\,\mathrm{d}A-\bar{\beta}_{\Omega}=0. \label{eq63}
\end{equation}
Approximating the integral by two-dimensional Gaussian quadrature gives
\begin{equation}
	G_{\Omega}\left(c_{00}^{*}\right)=\displaystyle\sum_{g=1}^{N_G}\omega_g\,\dfrac{1}{2}
	\left[1+\tanh\left(c_{00}^{*}+\displaystyle\sum_{1\le m+n\le 3}c_{mn}\dfrac{\xi\left(\mathbf{x}_{\Omega,g}\right)^m\eta\left(\mathbf{x}_{\Omega,g}\right)^n}{m!n!}\right)\right]-\bar{\beta}_{\Omega}=0, \label{eq64}
\end{equation}
which is solved using the bracketed Newton iteration of Section~\ref{s3.4.1}. The target cell-center value is then replaced by $c_{00}^*$, and the nonconstant coefficients are refitted via Section~\ref{s3.4.3}. This correction-refit cycle is repeated until the numerical integral constraint is satisfied. Finally, all ten polynomial coefficients are refined by a single Gauss-Newton step using the two-phase form of Eq.~(\ref{eq33}) with $\lambda^h=0$, followed by a final adjustment of $c_{00}$ via Eq.~(\ref{eq64}) to restore the target-cell average.

\subsection{Interface normals, curvature, and three-phase junctions}\label{s3.5}

The reconstructed polynomials provide analytical expressions for pairwise normals and curvatures. For interface 12, defining $Q_{12} = Q_1 - Q_2$ and $c_{mn} = c_{mn,1} - c_{mn,2}$, the unit normal $\mathbf{n}_{12} = \nabla Q_{12}/\lvert\nabla Q_{12}\rvert$ at the cell center reduces to
\begin{equation}
	\mathbf{n}_{12}=\dfrac{1}{\sqrt{c_{01}^2\Delta x^{2}+c_{10}^2\Delta y^{2}}}
	\left[
	\begin{matrix}
		c_{10}\Delta y\\
		c_{01}\Delta x
	\end{matrix}
	\right]. \label{eq65}
\end{equation}
By the divergence theorem, the cell-averaged curvature $\overline{\kappa}_{12}$ in $\Omega_{ij}$ is evaluated as
\begin{equation}
	\overline{\kappa}_{12}	=\dfrac{1}{A_{\Omega}}\displaystyle\iint_{\Omega}
	\left(\nabla\cdot\mathbf{n}_{12}\right)\mathrm{d}A
	=\dfrac{1}{A_{\Omega}}\displaystyle\sum_{\iota\subset\partial\Omega_{ij}}\left|\iota\right|\overline{\mathbf{n}}_{12,\iota}\cdot\boldsymbol{\nu}_{\iota}, \label{eq66}
\end{equation}
where $\lvert\iota\rvert$ is the length of face $\iota$ and $\boldsymbol{\nu}_{\iota}$ is its outward unit normal. Because reconstructions from adjacent cells generally differ on their shared face, the face-averaged interface normal at face $i+1/2$ is computed by averaging the left ($Q_{12}^{-}$ from $\Omega_{ij}$) and right ($Q_{12}^{+}$ from $\Omega_{i+1,j}$) reconstructions via Gaussian quadrature,
\begin{equation}
	\left.\overline{\mathbf{n}}_{12,\iota}\right|_{i+1/2,\,j}=\displaystyle\sum_{g=1}^{N_{G,\kappa}}\dfrac{\omega_g}{2}
	\left[\dfrac{\nabla Q_{12}^{-}}{\left|\nabla Q_{12}^{-}\right|}+\dfrac{\nabla Q_{12}^{+}}{\left|\nabla Q_{12}^{+}\right|}\right]. \label{eq67}
\end{equation}

The three-phase junction location $\mathbf{x}_T$ is determined directly by the coincidence of the auxiliary functions,
\begin{equation}
	Q_1\left(\mathbf{x}_T\right)=Q_2\left(\mathbf{x}_T\right)=Q_3\left(\mathbf{x}_T\right)=0. \label{eq68}
\end{equation}
Near the interface, the pairwise auxiliary function satisfies
\begin{equation}
	\nabla\left(Q_k-Q_l\right)=\dfrac{\mathbf{n}_{kl}}{2\varepsilon_{kl}}. \label{eq69}
\end{equation}
Applying the identity $\nabla(Q_1-Q_2)+\nabla(Q_2-Q_3)+\nabla(Q_3-Q_1) = \mathbf{0}$ yields
\begin{equation}
	\dfrac{\mathbf{n}_{12}}{\varepsilon_{12}}+\dfrac{\mathbf{n}_{23}}{\varepsilon_{23}}+\dfrac{\mathbf{n}_{31}}{\varepsilon_{31}}=\mathbf{0}. \label{eq70}
\end{equation}
Because the interface thickness parameters and surface tension coefficients satisfy Eq. (\ref{eq5.1}), the diffuse-interface equilibrium recovers the static force balance in Eq.~(\ref{eq8}) at the three-phase contact line.

\section{Numerical implementation}\label{s4}

\subsection{Classification of interface cells}\label{s4.1}

To avoid unnecessary nonlinear three-phase solves in two-phase regions, each cell is dynamically assigned to either LM (Section~\ref{s3.3}) or FAST (Section~\ref{s3.4}) based on the volume-fraction distribution in its $5 \times 5$ stencil. Cell $\Omega_{ij}$ is identified as a candidate interface cell if and only if
\begin{equation}
	\max_{k}\overline{\alpha}_{k,\Omega}<0.995. \label{eq72}
\end{equation}
For each candidate cell, we find the minimum among the stencil-wise phase maxima,
\begin{equation}
	A_{\min}=\min_{k}\left(\max_{L\in S}\overline{\alpha}_{k,L}\right),\qquad k_{\min}=\underset{k}{\operatorname{arg\,min}}\left(\max_{L\in S}\overline{\alpha}_{k,L}\right). \label{eq73}
\end{equation}
If $A_{\min} < 10^{-4}$, phase $k_{\min}$ is neglected and $\Omega_{ij}$ is classified as a two-phase cell (solved by FAST); otherwise, it is classified as a three-phase cell (solved by LM).

\subsection{Criteria for direct curvature evaluation}\label{s4.2}

Let $\overline{\mathbf{n}}_{kl,\mathrm{E}}$, $\overline{\mathbf{n}}_{kl,\mathrm{W}}$, $\overline{\mathbf{n}}_{kl,\mathrm{S}}$, and $\overline{\mathbf{n}}_{kl,\mathrm{N}}$ denote the averaged interface normals on the east, west, south, and north faces of $\Omega_{ij}$, computed as in Section~\ref{s3.5}. To ensure consistent orientation across the cell, opposing face normals must satisfy
\begin{equation}
	\overline{\mathbf{n}}_{kl,\mathrm{W}}\cdot\overline{\mathbf{n}}_{kl,\mathrm{E}}>0,\qquad\overline{\mathbf{n}}_{kl,\mathrm{S}}\cdot\overline{\mathbf{n}}_{kl,\mathrm{N}}>0. \label{eq74}
\end{equation}
If all four face normals are valid and satisfy Eq.~(\ref{eq74}), the cell-averaged curvature $\overline{\kappa}_{kl}$ is evaluated directly via Eq.~(\ref{eq66}). For remaining interface cells, the curvature is extended by assigning the mean value of the nearest directly evaluated cells lying on the same pairwise interface within a prescribed search radius.

\section{Numerical results}\label{s5}

\subsection{Static two-phase interfaces}\label{s5.1}

\begin{figure}[pos=!ht]
	\centering
	\includegraphics[scale=1.0]{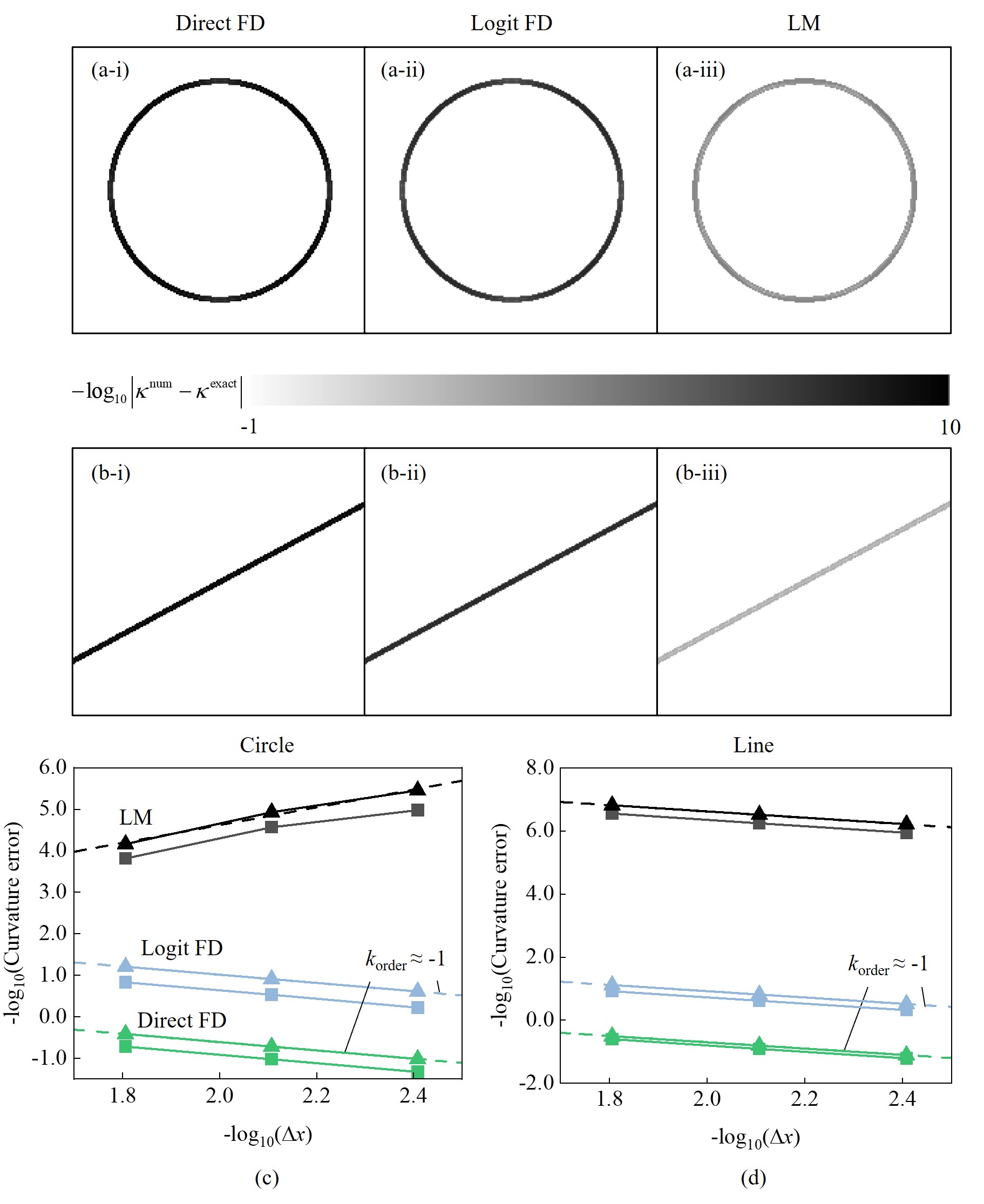}
	\caption{Comparison of curvature errors computed using direct finite differences, logit-transformed finite differences \cite[]{jainAccurateConservativePhasefield2022}, and the LM method. Panels (a) and (b) show the curvature error contours for a circular interface and a straight line, respectively, while (c) and (d) present the corresponding $E_{\infty}$ and $E_2$ errors. The LM method yields the smallest errors and achieves second-order convergence for the circular interface, whereas the other methods exhibit a convergence order of $-1$.} 
	\label{fig3}
\end{figure}

We first assess curvature accuracy on static circular and inclined straight diffuse interfaces (figures~\ref{fig3}(a) and (b)). The volume fractions follow
\begin{equation}
	\alpha_1\left(x,y\right)
	=\dfrac{1}{2}\left[1+\tanh\left(\dfrac{\varphi}{2\varepsilon}\right)\right],
	\qquad
	\alpha_2\left(x,y\right)=1-\alpha_1\left(x,y\right), \label{eq75}
\end{equation}
where the signed distance functions for the circle (radius $0.6$) and the line (inclined at $30^\circ$) are
\begin{equation}
	\varphi_{\mathrm{circle}}=0.6-\sqrt{x^2+y^2},
	\qquad
	\varphi_{\mathrm{line}}=-\dfrac{x}{2}+\dfrac{y\sqrt{3}}{2}. \label{eq76}
\end{equation}
The thickness parameter is set to $\varepsilon = 2\Delta x/ \ln(0.95/0.05)$ so that the transition region $0.05 < \alpha_1 < 0.95$ spans $4\Delta x$. This choice satisfies $\Delta x/(2\varepsilon)=\ln(19)/4\approx0.7361 < 0.7737$, ensuring third-order accuracy in the cell-center normal and second-order accuracy in the cell-center curvature under the assumptions of Appendix~\ref{appA}.

The computational domain $[-1, 1] \times [-1, 1]$ is discretized on uniform square grids of $128\times128$, $256\times256$, and $512\times512$ cells. Both LM and FAST are evaluated with $2\times2$, $4\times4$, and $8\times8$ Gauss quadrature rules. Curvature errors are measured in the $E_1$, $E_2$, and $E_\infty$ norms,
\begin{equation}
	E_1=\dfrac{1}{N_{\kappa}}\displaystyle\sum_{i=1}^{N_{\kappa}}
	\left|\kappa_i^{\mathrm{num}}-\kappa_i^{\mathrm{exact}}\right|,\qquad
	E_2=\sqrt{\dfrac{1}{N_{\kappa}}\displaystyle\sum_{i=1}^{N_{\kappa}}
		\left(\kappa_i^{\mathrm{num}}-\kappa_i^{\mathrm{exact}}\right)^2},\qquad
	E_{\infty}=\max_{1\le i\le N_{\kappa}}
	\left|\kappa_i^{\mathrm{num}}-\kappa_i^{\mathrm{exact}}\right|,
	\label{eq77}
\end{equation}
where $N_\kappa$ is the number of interface cells with valid curvature estimates.

Figure~\ref{fig3} compares LM against direct finite differences of $\alpha$ and finite differences applied to the logit-transformed volume fraction \cite[]{jainAccurateConservativePhasefield2022}. Figures~\ref{fig3}(a-i)-(a-iii) and (b-i)-(b-iii) show the curvature error contours for the circular interface and the straight line, respectively, where LM achieves an order-of-magnitude reduction in error. The corresponding error norms in figures~\ref{fig3}(c) and (d) confirm that LM yields the lowest curvature errors for both geometries, converging at second order for the circle. Although the logit transform improves upon direct finite differences, both finite-difference approaches exhibit $\mathcal{O}(1/\Delta x)$ error growth under refinement.

\begin{figure}[pos=!ht]
	\centering
	\includegraphics[scale=1.0]{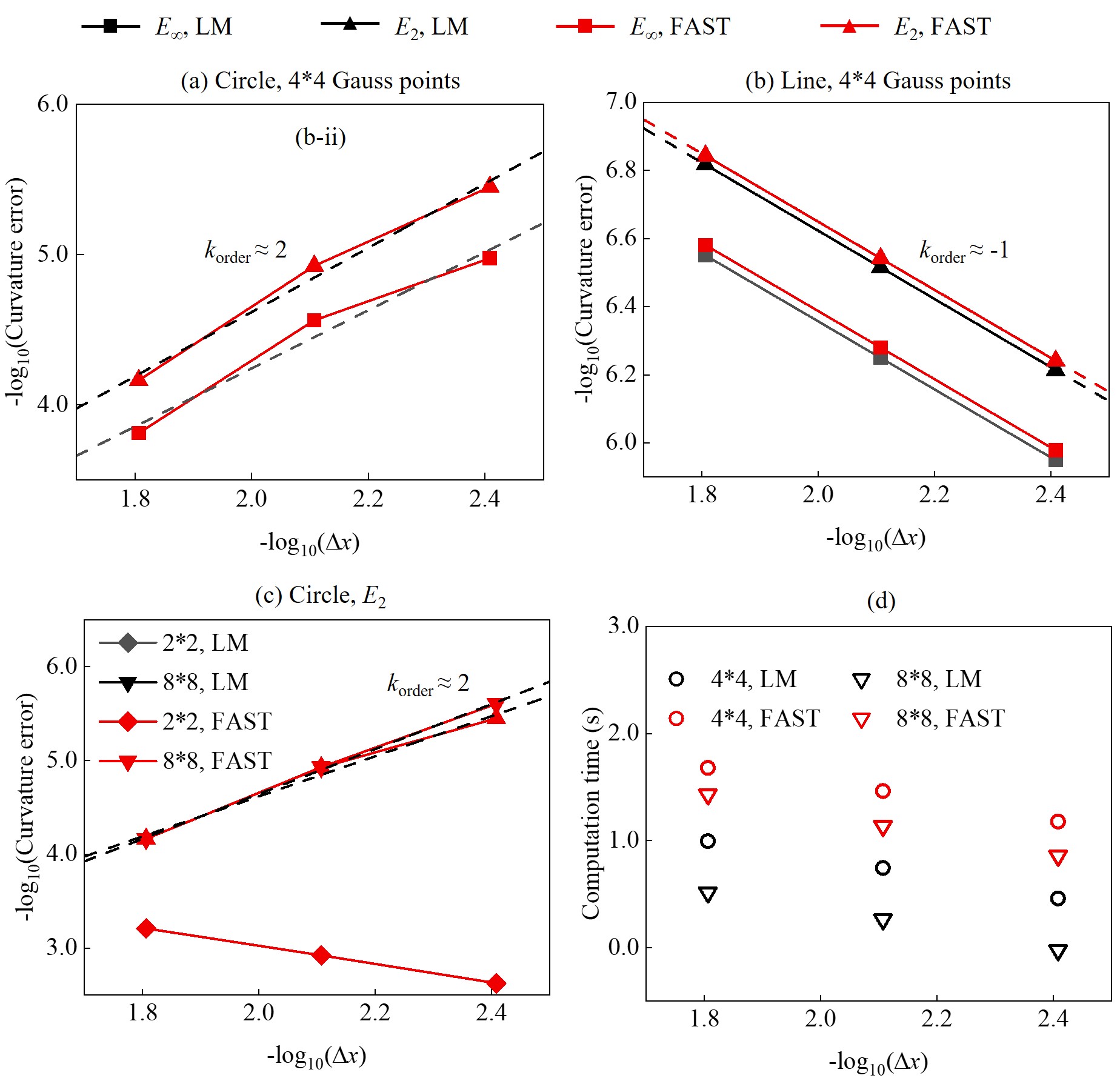}
	\caption{Comparison of curvature accuracy between the LM and FAST methods. Panels (a) and (b) show the convergence of the $E_{\infty}$ and $E_2$ errors with grid spacing using $4\times 4$ Gauss quadrature for a circular interface and a straight line, respectively; the LM and FAST results coincide with second-order convergence for the circular interface and are comparable for the straight line. (c) Convergence of the $E_2$ error with grid spacing for the circular interface using different numbers of Gauss quadrature points, where $4\times 4$ and $8\times 8$ quadrature yield identical results. (d) Comparison of computational time between the LM and FAST methods.} 
	\label{fig4}
\end{figure}

Figure~\ref{fig4} compares the LM and FAST methods. For the circular interface, the LM and FAST error curves coincide, with both methods converging at second order and reaching curvature errors of $\mathcal{O}(10^{-4})$ (figure~\ref{fig4}(a)). For the straight line, both methods yield curvature errors of $\mathcal{O}(10^{-6})$ and exhibit approximately $1/\Delta x$ error growth under mesh refinement (figure~\ref{fig4}(b)). Gaussian quadrature may contribute to this behavior, when the interface thickness scales with the grid spacing, quadrature errors do not necessarily decrease with refinement, and the rescaling of spatial derivatives amplifies them in the curvature calculation.

In the quadrature comparison for the circular interface (figure~\ref{fig4}(c)), the LM and FAST curves again coincide; both $4\times 4$ and $8\times 8$ Gaussian quadrature achieve second-order convergence with nearly identical curvature errors, whereas $2\times 2$ quadrature increases the error. Therefore, $4\times 4$ Gauss points are used for the two-dimensional cell integrals in all subsequent tests. All runs used a single core of an Intel Core i7-12700KF processor. FAST substantially reduces the reconstruction time relative to LM (figure~\ref{fig4}(d)), requiring approximately $1/5$ and $1/8$ of the LM runtime with $4\times 4$ and $8\times 8$ Gaussian quadrature, respectively.

\subsection{Static three-phase junction}\label{s5.2}

To evaluate curvature and junction-localization accuracy in three-phase configurations, we construct three curved pairwise interfaces meeting at $\mathbf{x}_T = (0.137, -0.083)$. The phase geometry is defined by
\begin{equation}
	G_k(\mathbf{x})=\mathbf{a}_k\cdot\left(\mathbf{x}-\mathbf{x}_T\right)+b_k\left|\mathbf{x}-\mathbf{x}_T\right|^2, \label{eq78}
\end{equation}
with coefficients $\mathbf{a}_k$ and $b_k$ listed in Table~\ref{tab1}. Using a common thickness parameter $\varepsilon_0 = 4\Delta x$, the auxiliary functions and volume fractions are prescribed as
\begin{equation}
	Q_k=\dfrac{G_k-G_3}{2\varepsilon_0}, \qquad \alpha_k=\dfrac{\exp\left(2Q_k\right)}{\displaystyle\sum_{j=1}^{3}\exp\left(2Q_j\right)}. \label{eq79}
\end{equation}

The domain $[-1, 1] \times [-1, 1]$ is discretized on uniform grids of $128 \times 128$, $256 \times 256$, and $512 \times 512$ cells. LM is used in three-phase regions, while both LM and FAST are compared in two-phase regions.

\begin{table}[htbp]
	\centering
	\caption{Geometry coefficients for the static three-phase junction.}
	\label{tab1}
	\renewcommand{\arraystretch}{2}
	\setlength{\tabcolsep}{18pt}
	\begin{tabular}{ccc}
		\toprule
		Phase $k$ & $\mathbf{a}_k$ & $b_k$ \\
		\midrule
		1 & $\left(\dfrac{1}{\sqrt{3}},0\right)$ & 0.160 \\
		2 & $\left(-\dfrac{1}{2\sqrt{3}},\dfrac{1}{2}\right)$ & -0.045 \\
		3 & $\left(-\dfrac{1}{2\sqrt{3}},-\dfrac{1}{2}\right)$ & -0.115 \\
		\bottomrule
	\end{tabular}
\end{table}

\begin{figure}[pos=!ht]
	\centering
	\includegraphics[scale=1.0]{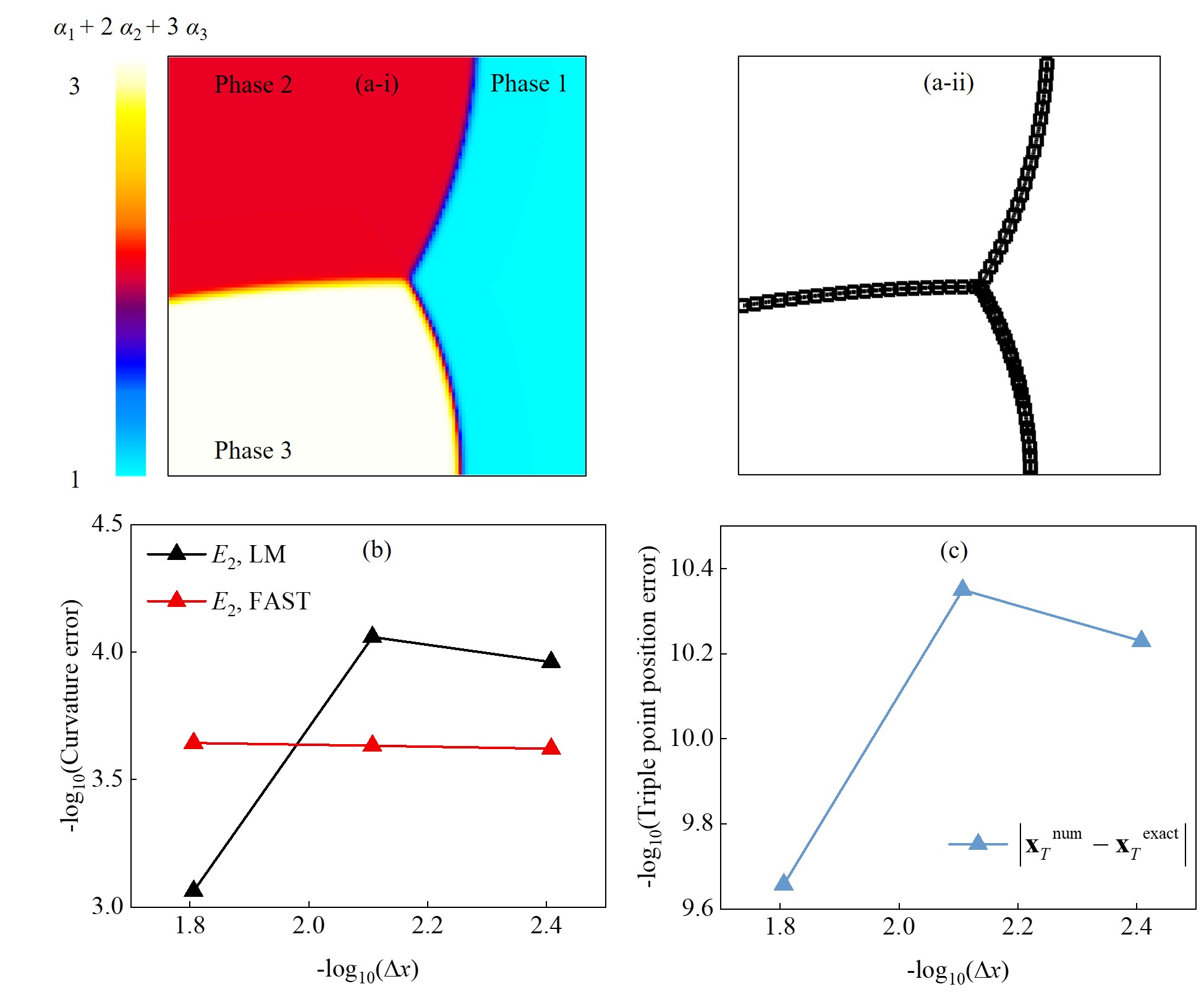}
	\caption{Curvature errors and three-phase junction localization for static three-phase interfaces. (a-i) Contours of the volume fraction distribution, where the blue, red, and white regions denote phases 1, 2, and 3, respectively. (a-ii) Three-phase interfaces reconstructed from the auxiliary functions (solid lines) compared with the analytic interface positions (symbols). (b) Curvature errors computed using the LM method over the entire domain and the FAST method in two-phase regions. (c) Position error of the three-phase junction.} 
	\label{fig5}
\end{figure}

The reconstructed interfaces are visually indistinguishable from the exact analytical curves (figure~\ref{fig5}(a)). Figures~\ref{fig5}(b) and (c) present the curvature errors and the junction position error $\lvert\mathbf{x}_T^{\mathrm{num}} - \mathbf{x}_T^{\mathrm{exact}}\rvert$. Despite overlapping transition layers near the junction, both methods maintain curvature errors of $\mathcal{O}(10^{-3})$ across all tested grids, and the junction position error is $\mathcal{O}(10^{-10})$.

\subsection{Complex interface configurations}\label{s5.3}

We next examine the ability of the method to resolve closely spaced interfaces and its behavior at a degenerate four-branch intersection. Both tests are performed on $[-1, 1] \times [-1, 1]$ with a $128 \times 128$ uniform grid, using LM in three-phase regions and FAST in two-phase regions.

\begin{figure}[pos=!ht]
	\centering
	\includegraphics[scale=1.0]{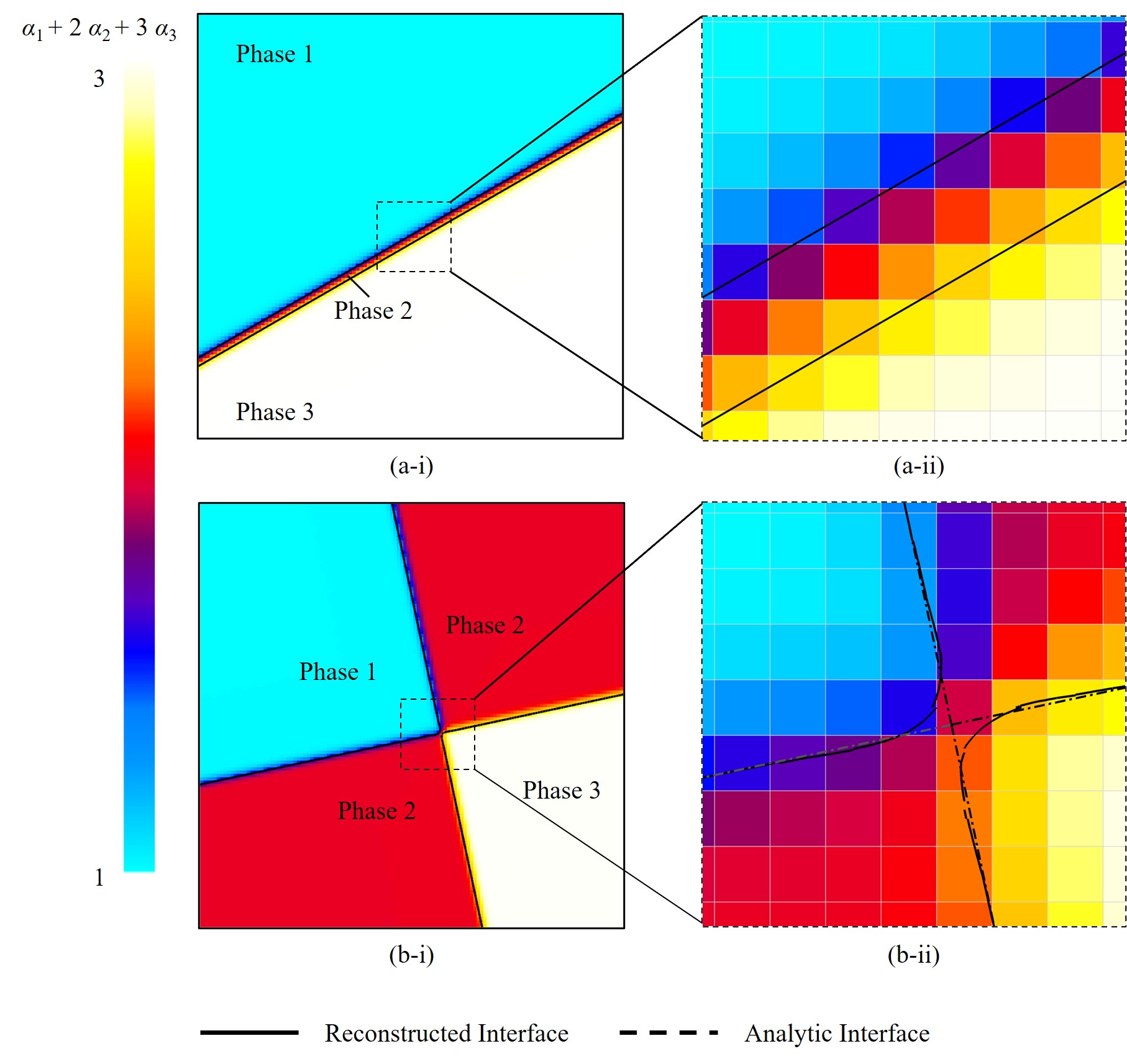}
	\caption{Interface reconstruction for complex interface configurations: (a) parallel interfaces 12 and 23 within the stencil, and (b) four interface branches meeting at a single point within the stencil. Panels (a-i) and (b-i) show the volume fraction distributions, while (a-ii) and (b-ii) present the corresponding enlarged views. The blue, red, and white regions denote phases 1, 2, and 3, respectively.} 
	\label{fig6}
\end{figure}

In the first test, interfaces 12 and 23 are parallel and separated by fewer than four grid spacings, so both lie within a single $5 \times 5$ stencil. Figure~\ref{fig6}(a-i) displays the volume-fraction field colored by $\alpha_1 + 2\alpha_2 + 3\alpha_3$, and the enlarged view in figure~\ref{fig6}(a-ii) confirms that the reconstructed interfaces coincide visually with the analytical ones, demonstrating that closely spaced interfaces are accurately separated.

In the second test, four interface branches meet at a single point (figure~\ref{fig6}(b)). Here, the reconstruction produces two disjoint interfaces, connecting diagonally opposite regions of phase 2 via a bridge approximately one cell wide. This behavior reflects the fundamental resolution limit imposed by finite interface thickness and cell averaging when multiple junctions coalesce. Accordingly, the junction reconstruction is intended for nondegenerate three-phase junctions rather than degenerate four-branch intersections or tightly clustered junctions.

\subsection{Pressure equilibrium of a stationary droplet}\label{s5.4}

To verify the coupled curvature and surface-tension discretization, we simulate a stationary two-dimensional circular droplet of radius $R_0 = 0.6\ \mathrm{m}$ with surface tension $\sigma = 1.0\ \mathrm{N/m}$ at ambient atmospheric pressure $p_0$. The exact Laplace pressure inside the droplet is $p_l = p_0 + \sigma/R_0$. The simulation is advanced for 60 acoustic times, up to $t/(R_0/c_0) = 60$, where $c_0$ denotes the sound speed in undisturbed water.

\begin{figure}[pos=!ht]
	\centering
	\includegraphics[scale=1.0]{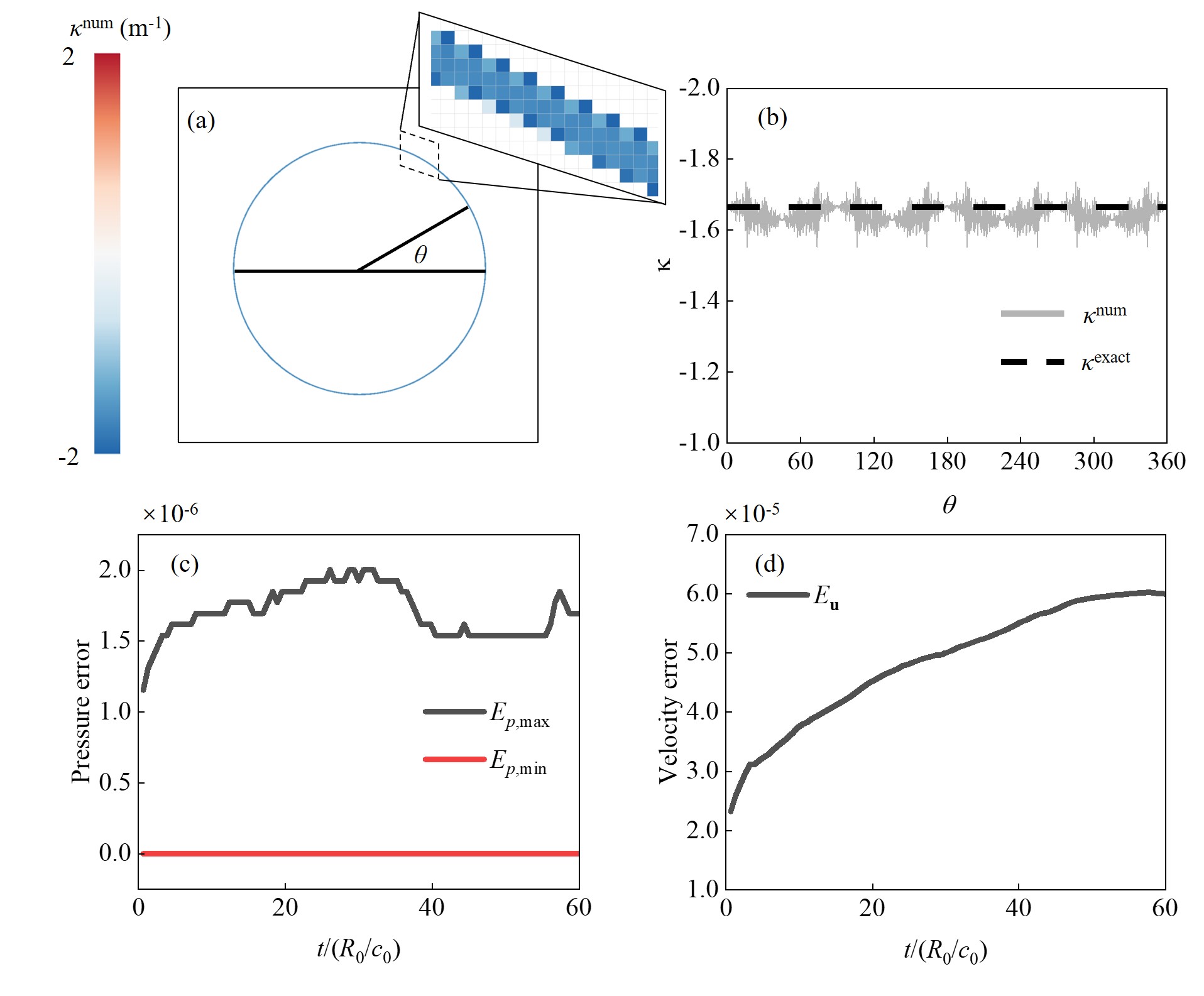}
	\caption{Pressure equilibrium of a stationary droplet with surface tension $\sigma = 1\ \mathrm{N/m}$ and radius $R_0 = 0.6\ \mathrm{m}$. (a) Interface curvature contours and enlarged view at $t/(R_0/c_0) = 60$. (b) Circumferential curvature distribution of the droplet. (c) Pressure error and (d) velocity error.} 
	\label{fig7}
\end{figure}

At $t/(R_0/c_0) = 60$, the FAST reconstruction preserves a nearly circular droplet and a uniform curvature field, exhibiting only minor oscillations at the outer edges of the diffuse layer (figure~\ref{fig7}(a)). The circumferential curvature deviates from the exact magnitude $1/R_0$ by approximately $0.1\ \mathrm{m}^{-1}$ (figure~\ref{fig7}(b)).

Figures~\ref{fig7}(c) and (d) track the temporal evolution of the pressure and velocity errors, defined as
\begin{equation}
	E_{p,\max}=\dfrac{p_{\max}-p_0-\dfrac{\sigma}{R_0}}{p_0},\qquad
	E_{p,\min}=\dfrac{p_{\min}-p_0}{p_0},\qquad
	E_{\mathbf{u}}=\dfrac{\max\left(\sqrt{u^2+v^2}\right)}
	{1\,\mathrm{m}/\mathrm{s}}, \label{eq81}
\end{equation}
where $p_{\max}$ and $p_{\min}$ are the global maximum and minimum pressures. Throughout the simulation, $E_{p,\max}$ fluctuates around $1.5 \times 10^{-6}$, $E_{p,\min}$ remains zero, and $E_{\mathbf{u}}$ stays at $\mathcal{O}(10^{-5})$, confirming that FAST accurately maintains the Laplace pressure jump with minimal spurious currents.

\subsection{Translating and deforming liquid lens}\label{s5.5}

\begin{figure}[pos=!ht]
	\centering
	\includegraphics[scale=1.0]{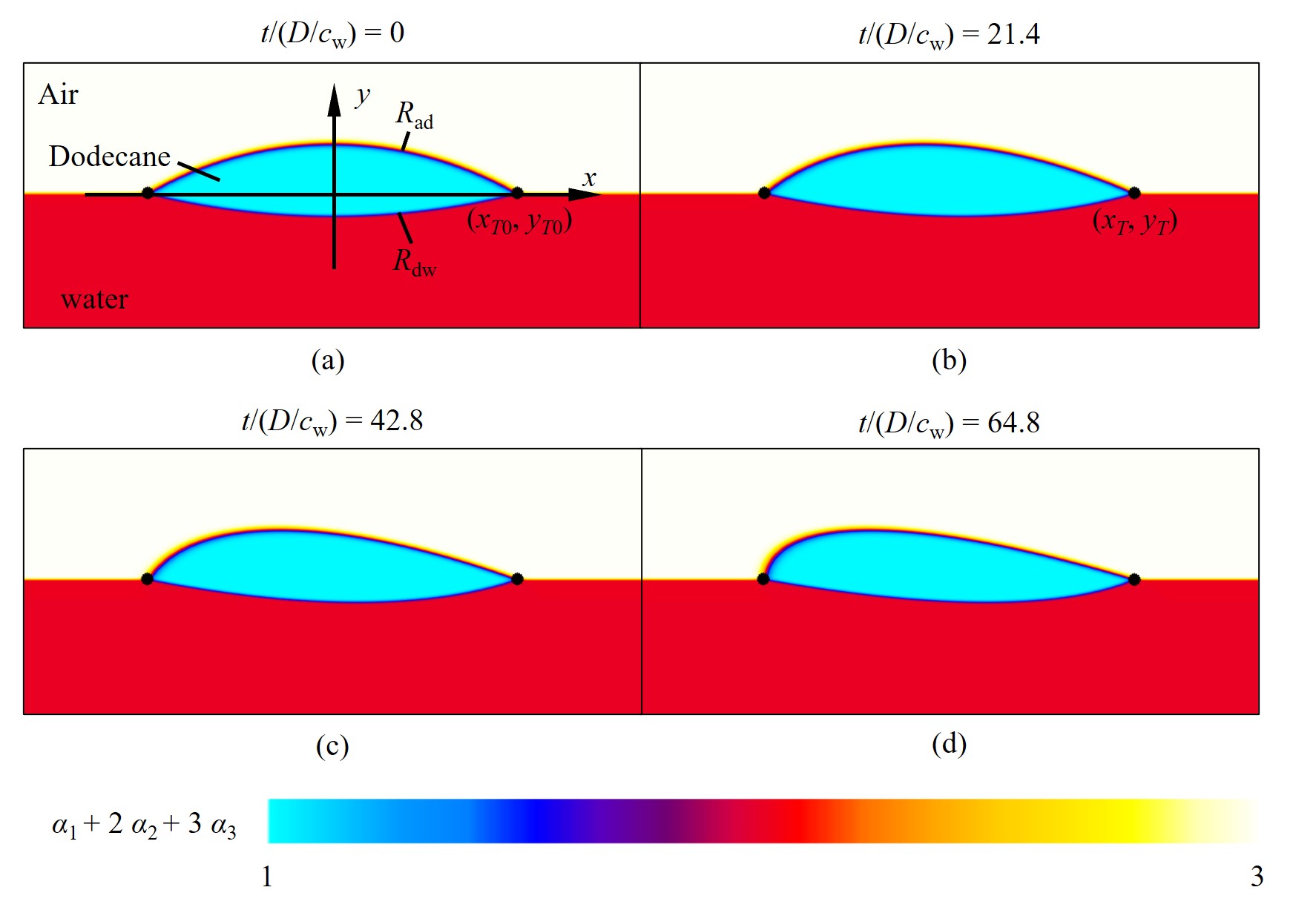}
	\caption{Deformation of a liquid lens. A dodecane lens rests at an air-water interface and deforms under convective shear. The corresponding times are (a) $t/(D/c_{\mathrm{w}}) = 0$, (b) $t/(D/c_{\mathrm{w}}) = 21.4$, (c) $t/(D/c_{\mathrm{w}}) = 42.8$, and (d) $t/(D/c_{\mathrm{w}}) = 64.8$. Solid circles denote the three-phase junction positions obtained from the interface reconstruction.} 
	\label{fig8}
\end{figure}

A deforming liquid lens is simulated to test dynamic reconstruction of three-phase interfaces and junctions. Initially, a dodecane lens rests at an air-water interface at atmospheric pressure (figure~\ref{fig8}(a)), with surface tension coefficients $(\sigma_{\mathrm{dw}}, \sigma_{\mathrm{wa}}, \sigma_{\mathrm{ad}}) = (0.0516, 0.0717, 0.0250)\ \mathrm{N/m}$. The upper and lower circular arcs have radii $R_{\mathrm{ad}} = 0.5986\ \mathrm{m}$ and $R_{\mathrm{dw}} = 1.2363\ \mathrm{m}$, matching the Laplace pressure jumps across both interfaces. The initial triple junctions are located at $(x_{T0}, y_{T0}) = (\pm 0.3, 0)\ \mathrm{m}$, defining a lens diameter $D = 0.6\ \mathrm{m}$. At $t/(D/c_{\mathrm{w}}) = 0$ (where $c_{\mathrm{w}}$ is the sound speed in undisturbed water), a shear velocity profile $u(y) = 20 \sin[\pi(y + 1)]\ \mathrm{m/s}$ is imposed.

As the shear flow advects and deforms the lens, the junctions located from the reconstructed auxiliary functions (black dots) remain tightly aligned with the visible interface intersections in the volume-fraction field throughout the evolution (figures~\ref{fig8}(b)-(d)).

\subsection{Shock-induced bubble collapse}\label{s5.6}

We next test the reconstruction in a strongly nonlinear two-phase flow by simulating the shock-induced collapse of an air bubble ($R_0 = 1\ \mathrm{mm}$) in water. Both phases are initially at atmospheric pressure, and an upward-propagating shock of pressure $p_s = 9 \times 10^7\ \mathrm{Pa}$ impacts the bubble at $t = t_s$.

\begin{figure}[pos=!ht]
	\centering
	\includegraphics[scale=1.0]{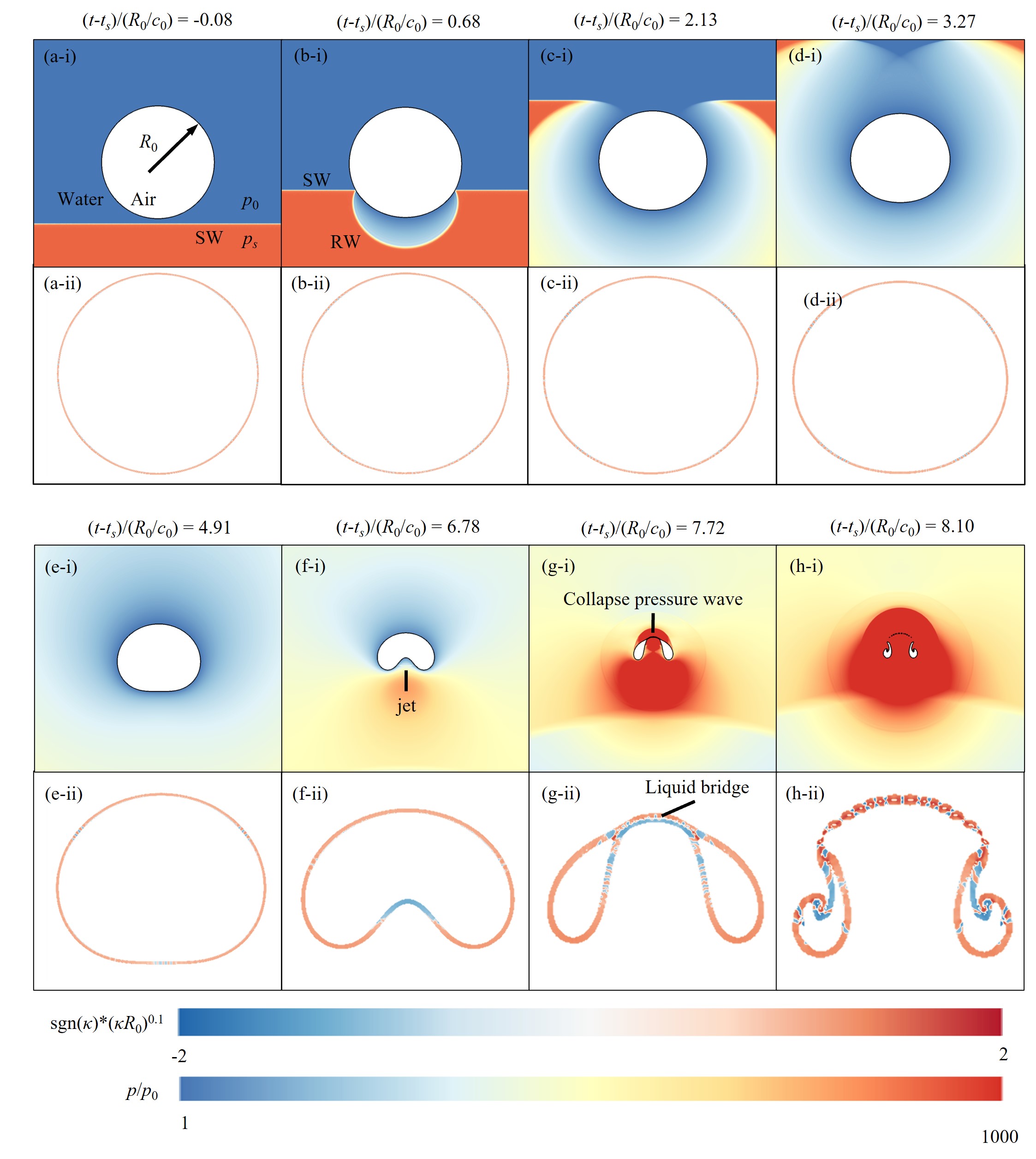}
	\caption{Shock-induced collapse of a $1\ \mathrm{mm}$-radius air bubble initially at ambient temperature and atmospheric pressure in water, driven by a shock of strength $p_s = 9 \times 10^7\ \mathrm{Pa}$. Panels (a-i)-(h-i) show pressure contours at $(t - t_s)/(R_0/c_0) = -0.08$, $0.68$, $2.13$, $3.27$, $4.91$, $6.78$, $7.72$, and $8.10$, and the corresponding curvature distributions are shown in (a-ii)-(h-ii).} 
	\label{fig9}
\end{figure}

Upon impact, a reflected rarefaction wave propagates downward (figure~\ref{fig9}(b-i)). As the shock traverses the bubble, the high post-shock pressure accelerates the lower interface upward, compressing and curving the bubble (figures~\ref{fig9}(c-i)-(e-i)) to form a high-speed axial liquid jet (figure~\ref{fig9}(f-i)). When the jet impacts the upper interface, it generates a localized high-pressure region and a collapse pressure wave (figure~\ref{fig9}(g-i)), subsequently piercing the bubble and splitting it into two nearly symmetric daughter bubbles (figure~\ref{fig9}(h-i)).

Figures~\ref{fig9}(a-ii)-(h-ii) show the reconstructed curvature, scaled as $\mathrm{sgn}(\kappa)(\lvert\kappa\rvert R_0)^{0.1}$ to visualize both small and large magnitudes. Prior to jet impact, the curvature sign accurately captures the concavity reversal along the indenting lower interface (figure~\ref{fig9}(f-ii)). At impact, the method resolves the thin liquid bridge and the opposing curvature signs on its two sides, consistent with the opposing interface normals (figure~\ref{fig9}(g-ii)). During topological breakup, localized curvature oscillations appear near the pinch-off site (figure~\ref{fig9}(h-ii)), while away from this region the reconstructed curvature smoothly tracks the symmetric daughter bubbles.

\subsection{Micro-explosion and breakup of an emulsion droplet}\label{s5.7}

\begin{figure}[pos=!ht]
	\centering
	\includegraphics[scale=1.0]{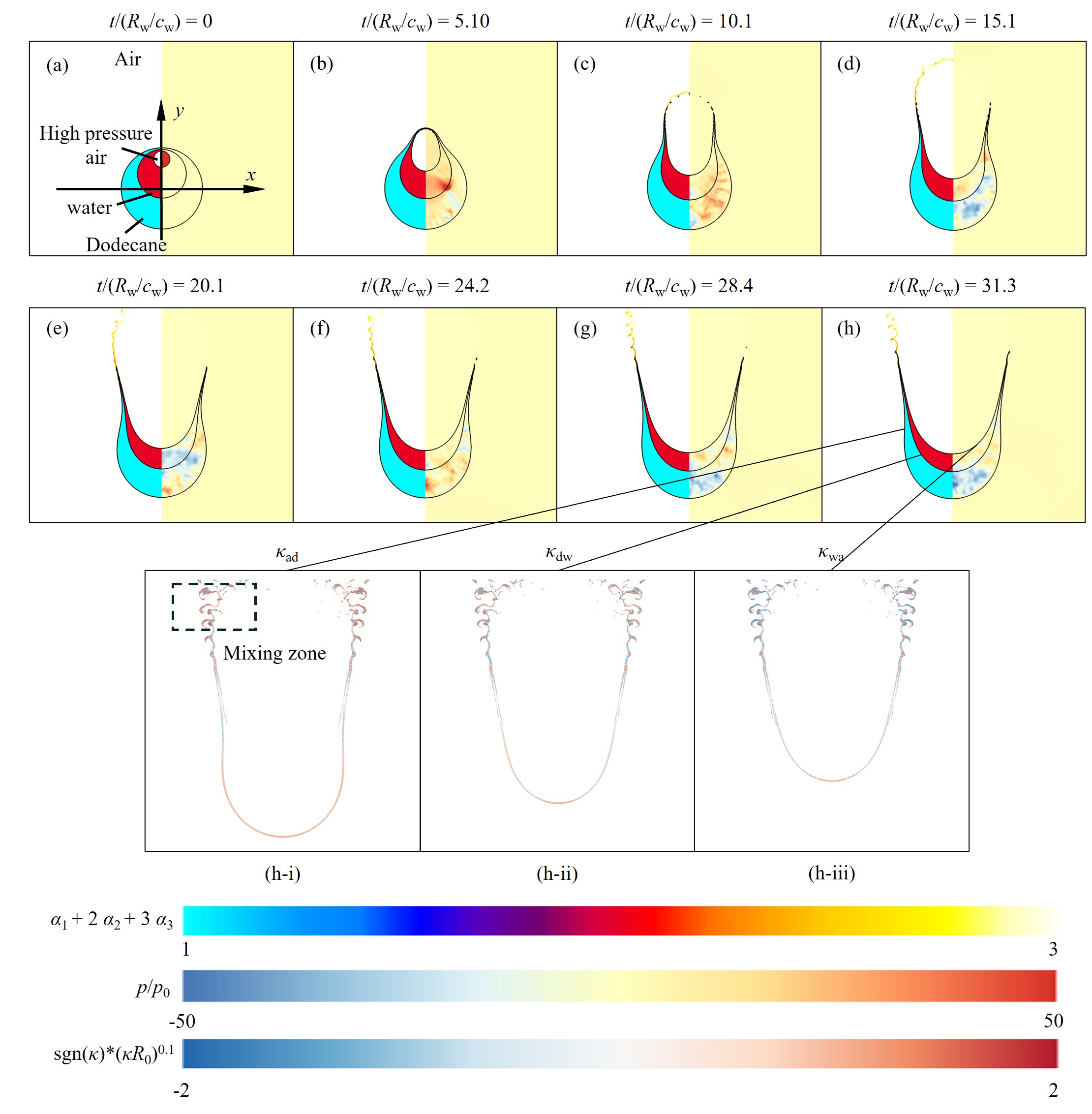}
	\caption{Breakup of a water-in-dodecane emulsion droplet induced by a high-temperature, high-pressure bubble located inside the water, shown in (a)-(h) at $t/(R_{\mathrm{w}}/c_{\mathrm{w}}) = 0$, $5.10$, $10.1$, $15.1$, $20.1$, $24.2$, $28.4$, and $31.3$. In each panel, the left half shows the volume fraction contours, where blue, red, and white denote dodecane, water, and air, respectively, and the right half shows the pressure contours. The curvature contours of the three pairwise interfaces at the instant of (h) are shown in (h-i)-(h-iii).} 
	\label{fig10}
\end{figure}

Finally, we consider the micro-explosion of a water-in-oil emulsion droplet, which is a strongly nonlinear three-phase flow involving severe deformation, ligament breakup, and topological reconnections. Rapid vaporization of a superheated water inclusion is modeled by placing a hot, pressurized air bubble inside the water phase. The dodecane droplet ($R_{\mathrm{d}} = 1\ \mathrm{mm}$) is centered at the origin, the water inclusion ($R_{\mathrm{w}} = 0.6\ \mathrm{mm}$) at $y_{\mathrm{w}} = 0.3609\ \mathrm{mm}$, and the internal air bubble ($R_{\mathrm{a}} = 0.2\ \mathrm{mm}$) at $y_{\mathrm{a}} = 0.7219\ \mathrm{mm}$, all aligned along the $y$-axis (figure~\ref{fig10}(a)). Ambient air, dodecane, and water start at ambient temperature and atmospheric pressure $p_0$, whereas the air bubble is initialized at $p_{\mathrm{a}} = 200p_0$ and $T_{\mathrm{a}} = 900\ \mathrm{K}$.

The high internal pressure drives rapid bubble expansion, displacing the surrounding water and breaching the upper oil-water interface once inertial forces overcome capillary resistance, thereby forming liquid ligaments on both sides (figures~\ref{fig10}(b)-(c)). Continued expansion stretches and thins these ligaments until capillary instabilities trigger necking and pinch-off into secondary droplets (figures~\ref{fig10}(d)-(h)).

Figures~\ref{fig10}(h-i)-(h-iii) display the three pairwise curvature fields at $t/(R_{\mathrm{w}}/c_{\mathrm{w}}) = 31.3$ (where $c_\mathrm{w}$ denotes the sound speed in undisturbed water), corresponding from bottom to top to the air-dodecane, dodecane-water, and water-air interfaces. The reconstruction cleanly separates all three pairwise interfaces despite extensive ligament stretching and breakup. Localized curvature oscillations occur only near ligament tips and breakup sites where interfaces approach one another or undergo reconnection; wherever the pairwise interfaces remain distinct, the reconstructed curvature accurately reflects the local geometry.

Together, the shock-induced bubble collapse and emulsion-droplet micro-explosion benchmarks demonstrate that the auxiliary-function reconstruction robustly handles large deformations, breakup, and connectivity changes, while extracting individual pairwise normals and curvatures directly from differences of shared auxiliary functions.

\section{Conclusions}\label{s6}

We have developed a unified geometric reconstruction method for diffuse interfaces in compressible three-phase flows. When the interface thickness scales with the grid spacing, direct differentiation of cell-averaged volume fractions, even after a nonlinear transformation, produces curvature errors that grow under mesh refinement. By explicitly imposing nonlinear cell-integral volume-fraction constraints on local cubic polynomials of smooth auxiliary functions, the method recovers pairwise interface normals and curvatures via analytic differentiation and locates three-phase junctions directly where the auxiliary functions coincide.

This approach recovers high-order geometric accuracy from cell-averaged volume fractions even when the diffuse interface spans a fixed number of grid cells. For interfaces with uniformly bounded $C^4$ signed distance functions on uniform two-dimensional grids, we proved that the equal-weight two-phase least-squares reconstruction achieves third-order accuracy in the cell-center normal and second-order accuracy in both cell-center and cell-averaged curvature. A matching worst-case lower bound further establishes that second-order curvature accuracy is optimal for any algorithm relying solely on cell-averaged volume fractions. Circular-interface tests confirm this second-order convergence, whereas direct and logit-transformed finite-difference methods exhibit increasing errors under mesh refinement.

Exploiting a locally planar two-phase inversion substantially reduces the computational cost of nonlinear reconstruction. On the circular interface, the fast two-phase (FAST) reconstruction matches the curvature accuracy and second-order convergence of the full Levenberg-Marquardt (LM) reconstruction, while requiring only about one-fifth and one-eighth of the LM runtime with $4\times 4$ and $8\times 8$ Gaussian quadrature, respectively.

The shared auxiliary-function representation also separates individual pairwise interfaces within overlapping transition layers. In static three-phase tests, the junction position is recovered to $\mathcal{O}(10^{-10})$ accuracy, and parallel interfaces separated by fewer than four grid spacings are cleanly resolved. In dynamic simulations, the method preserves the Laplace pressure jump with small spurious velocities and accurately tracks moving three-phase junctions under shear deformation. Furthermore, in strongly nonlinear flows such as shock-induced bubble collapse and emulsion-droplet micro-explosion, the method resolves curvature variations during large interface deformation, jetting, ligament stretching, and breakup.

\section*{Acknowledgements}

\begin{sloppypar}
	
	This study was supported by the National Natural Science Foundation of China (Nos. 12472249, 12325206 and U2441210), the 2025 Special Programme for Enhancing the Research and Innovation Capabilities of Graduate Students at Beijing Institute of Technology (No. 2025YCXZ023), and the the Fundamental Research Funds for the Central Universities (XSQD-6120220065).
	
\end{sloppypar}

\section*{Declaration of Interests}
The authors report no conflict of interest.

\appendix
\section{Error analysis}\label{appA}

We analyze the convergence rate of the equal-weight, two-phase least-squares reconstruction of Sections~\ref{s3.2} and \ref{s3.3} for interface 12 (Section~\ref{s3.5}) on a uniform square grid ($\Delta x = \Delta y$). Assume that the signed distance function $\varphi_{12}$ has a uniform $C^4$ bound in a fixed-width tubular neighborhood of the interface, and that the target cell center $(x_i, y_j)$ lies within $C_d\Delta x$ of $\varphi_{12} = 0$, where $C_d$ is independent of $\Delta x$, so that $\lvert\varphi_{12}(x_i, y_j)\rvert \leq C_d\Delta x$. The analysis assumes exact cell integration and excludes errors arising from numerical quadrature and incomplete convergence of the nonlinear solver.

\subsection{Stability of the cell integrals}\label{appA.1}

Using the dimensionless coordinates $(\xi, \eta)$ and $5 \times 5$ stencil $S$ of Section~\ref{s3.2}, let $Q^{\mathrm{exact}}$ denote the exact auxiliary function and $Q$ its cubic reconstruction,
\begin{equation}
	Q^{\mathrm{exact}}\left(\xi,\eta\right)=\dfrac{1}{2\varepsilon_{12}}\varphi_{12}\left(x_i+\xi\Delta x,\,y_j+\eta\Delta y\right),
	\qquad Q\left(\xi,\eta\right)=\displaystyle\sum_{m+n\le 3}c_{mn}\dfrac{\xi^m\eta^n}{m!n!},\label{eq82}
\end{equation}
where $c_{mn} = c_{mn,1} - c_{mn,2}$ and $\varepsilon_{12} \propto \Delta x$. Under the two-phase profile in Eq.~(\ref{eq48}), the reconstructed and exact cell-averaged volume fractions in any cell $L \in S$ are
\begin{equation}
	\widehat{\alpha}_{1,L}\left(Q\right)
	=\dfrac{1}{A_L}\displaystyle\iint_L\dfrac{1}{2}
	\left(1+\tanh Q\right)\mathrm{d}A,\qquad 
	\overline{\alpha}_{1,L}
	=\dfrac{1}{A_L}\displaystyle\iint_L\dfrac{1}{2}
	\left(1+\tanh Q^{\mathrm{exact}}\right)\mathrm{d}A.\label{eq83}
\end{equation}
In the two-phase limit, the third-phase residual vanishes, so the reduced residual in Eq.~(\ref{eq25}) simplifies to
\begin{equation}
	\widetilde{\mathbf{R}}_L=\left(\sqrt{2}\left(\widehat{\alpha}_{1,L}-\overline{\alpha}_{1,L}\right),\,0\right)^{\mathrm{T}}, \label{eq84}
\end{equation}
and the equal-weight least-squares objective is
\begin{equation}
	\mathcal{F}\left(\mathbf{c}\right)=\displaystyle\sum_{L\in S}\left[\widehat{\alpha}_{1,L}\left(Q\right)-\overline{\alpha}_{1,L}\right]^2. \label{eq85}
\end{equation}
Let $\mathbf{R}(Q)$ denote the full two-phase residual vector. Setting $I_r = [r-1/2, r+1/2]$, let $\widehat{L} = I_r \times I_s$ and $\widehat{S} = [-5/2, 5/2] \times [-5/2, 5/2]$ denote the dimensionless cell and stencil, respectively; the cell-area factor in Eq.~(\ref{eq83}) cancels under this transformation.

\begin{lemma}\label{lem1}
	Suppose $Q^{(a)}$ and $Q^{(b)}\in\mathbb{P}^3$ satisfy $\|Q\|_{\infty} < K$ and $\|\nabla_{\xi,\eta}Q\|_{\infty} \leq B$ on $\widehat{S}$, where $K$ and $B$ are independent of $\Delta x$. Define
	\begin{equation}
		B_0=\dfrac{12587}{4032},\qquad B_{\mathrm{crit}}=\dfrac{\pi}{2\sqrt{1+B_0}}. \label{eq86}
	\end{equation}
	If $B < B_{\mathrm{crit}}$, there exists a constant $C_{\mathrm{stab}} > 0$, independent of $\Delta x$, such that
	\begin{equation}
		\left\|Q^{\left(a\right)}-Q^{\left(b\right)}\right\|_{C^2\left(\widehat{S}\right)}
		\le C_{\mathrm{stab}}
		\left\|\mathbf{R}\left(Q^{\left(a\right)}\right)
		-\mathbf{R}\left(Q^{\left(b\right)}\right)\right\|_2. \label{eq87}
	\end{equation}
\end{lemma}

\begin{proof}
	Consider the one-dimensional basis functions
	\begin{equation}
		p_0(t)=\dfrac{1}{\sqrt{5}},
		\qquad
		p_1(t)=\dfrac{t}{\sqrt{10}},
		\qquad
		p_2(t)=\dfrac{t^2-\dfrac{25}{12}}{\sqrt{14}},
		\qquad
		p_3(t)=\dfrac{t^3-\dfrac{73t}{20}}{\sqrt{72/5}}, \label{eq88}
	\end{equation}
	whose cell integrals satisfy the discrete orthogonality relation
	\begin{equation}
		\displaystyle\sum_{r=-2}^{2}\left(\displaystyle\int_{I_r}p_m\right)\left(\displaystyle\int_{I_r}p_{m'}\right)=\delta_{mm'}. \label{eq89}
	\end{equation}
	Define the two-dimensional tensor-product basis $\psi_{mn}(\xi,\eta) = p_m(\xi)p_n(\eta)$ for $m + n \leq 3$. The unweighted cell-integral matrix $\mathbf{M}^0$ then satisfies
	\begin{equation}
		M^{0}_{L,mn}=\displaystyle\int_{\widehat{L}}\psi_{mn},\qquad\left(\mathbf{M}^{0}\right)^{\mathrm{T}}\mathbf{M}^{0}=\mathbf{I}_{10}. \label{eq90}
	\end{equation}
	
	For any positive weight $w$ satisfying $\lvert\nabla_{\xi,\eta}w\rvert \leq 2Bw$, define
	\begin{equation}
		\overline{w}_L=\displaystyle\int_{\widehat{L}}w,
		\qquad
		M\left[w\right]_{L,mn}=\dfrac{1}{\overline{w}_L}\displaystyle\int_{\widehat{L}}w\psi_{mn},
		\qquad
		\operatorname{Var}_L\left(f\right)=\displaystyle\int_{\widehat{L}}\left(f-\displaystyle\int_{\widehat{L}}f\right)^2.\label{eq91}
	\end{equation}
	Applying the Cauchy-Schwarz and Poincar\'e inequalities on the unit square $\widehat{L}$ gives
	\begin{equation}
		\begin{aligned}
			\left|M\left[w\right]_{L,mn}-M^{0}_{L,mn}\right|^2
			&\le \dfrac{\operatorname{Var}_L\left(w\right)}{\overline{w}_L^{\,2}}
			\operatorname{Var}_L\left(\psi_{mn}\right),\\
			\operatorname{Var}_L\left(w\right)
			&\le\dfrac{1}{\pi^{2}}\displaystyle\int_{\widehat{L}}\left|\nabla_{\xi,\eta}w\right|^2
			\le \dfrac{4B^2}{\pi^2}\left[\operatorname{Var}_L\left(w\right)+\overline{w}_L^{\,2}\right].
		\end{aligned} \label{eq92}
	\end{equation}
	Let $N_m=\int_{-5/2}^{5/2}p_m^2\,\mathrm{d}t$; direct integration yields $[N_0, N_1, N_2, N_3] = [1, 25/24, 625/504, 23525/12096]$. By discrete orthogonality,
	\begin{equation}
		\displaystyle\sum_{m+n\le 3}\displaystyle\sum_{L\in S}\operatorname{Var}_L\left(\psi_{mn}\right)=\displaystyle\sum_{m+n\le 3}\left(N_mN_n-1\right)=B_0. \label{eq93}
	\end{equation}
	Summing the squared entrywise differences therefore gives
	\begin{equation}
		\left\|\mathbf{M}[w]-\mathbf{M}^{0}\right\|_2\le\left\|\mathbf{M}[w]-\mathbf{M}^{0}\right\|_{\mathrm{F}}\le\sqrt{\dfrac{4B^{2}B_0}{\pi^2-4B^2}}<1,\label{eq94}
	\end{equation}
	which implies that the smallest singular value of $\mathbf{M}[w]$ has a uniform positive lower bound.
	
	Now set $Q_\tau = \tau Q^{(a)} + (1-\tau)Q^{(b)}$ and $\beta(Q) = [1 + \tanh(Q)]/2$. With $w = \int_{0}^{1}\beta'(Q_\tau)\,\mathrm{d}\tau$, we have
	\begin{equation}
		\beta\left(Q^{\left(a\right)}\right)-\beta\left(Q^{\left(b\right)}\right)=w\left(Q^{\left(a\right)}-Q^{\left(b\right)}\right). \label{eq95}
	\end{equation}
	Since $\beta'(Q) = \operatorname{sech}^2(Q)/2$ and $\lvert\beta''(Q)\rvert \leq 2\beta'(Q)$, the weight $w$ is uniformly bounded below by a positive constant and satisfies $\lvert\nabla_{\xi,\eta}w\rvert \leq 2Bw$. Letting $\mathbf{v}$ collect the coefficients of $Q^{(a)} - Q^{(b)}$ in the basis $\{\psi_{mn}\}$, the vector of differences in predicted phase-1 volume fractions is $\operatorname{diag}(\overline{w}_L)\mathbf{M}[w]\mathbf{v}$, whose Euclidean norm equals $\|\mathbf{R}(Q^{(a)}) - \mathbf{R}(Q^{(b)})\|_2/\sqrt{2}$. Combining the uniform lower bounds on $\overline{w}_L$ and the smallest singular value of $\mathbf{M}[w]$ with norm equivalence in finite dimensions yields Eq.~(\ref{eq87}).
\end{proof}

\subsection{Error estimates for the normal and curvature}\label{appA.2}

\begin{theorem}\label{thm1}
	Under the assumptions of Lemma~\ref{lem1}, suppose $\Delta x/(2\varepsilon_{12}) < B_{\mathrm{crit}}$. For sufficiently small $\Delta x$, the objective in Eq.~(\ref{eq85}) admits a local minimizer $Q^*$ near the cubic Taylor polynomial of $Q^{\mathrm{exact}}$ satisfying
	\begin{equation}
		\left\|Q^{*}-Q^{\mathrm{exact}}\right\|_{C^{2}\left(\widehat{S}\right)}\le C\left(\Delta x\right)^3. \label{eq96}
	\end{equation}
	At the target cell center, the reconstructed normal and curvature satisfy
	\begin{equation}
		\left|\mathbf{n}_{12}^{\mathrm{num}}-\mathbf{n}_{12}^{\mathrm{exact}}\right|\le C\left(\Delta x\right)^3,
		\qquad\left|\kappa_{12}^{\mathrm{num}}-\kappa_{12}^{\mathrm{exact}}\right|\le C\left(\Delta x\right)^2. \label{eq97}
	\end{equation}
\end{theorem}

\begin{proof}
	Let $T_3$ be the cubic Taylor polynomial of $Q^{\mathrm{exact}}$ about $(\xi, \eta) = (0, 0)$. From Eq.~(\ref{eq82}), its coefficients are
	\begin{equation}
		c_{mn}^{\mathrm{Tay}}=\dfrac{\left(\Delta x\right)^{m+n}}{2\varepsilon_{12}}\,\partial_x^m\partial_y^n\varphi_{12}\left(x_i,y_j\right),\qquad m+n\le 3, \label{eq98}
	\end{equation}
	and the Taylor remainder satisfies
	\begin{equation}
		\left\|T_3-Q^{\mathrm{exact}}\right\|_{C^2\left(\widehat{S}\right)}\le C\left(\Delta x\right)^3,\qquad
		\left\|\mathbf{R}\left(T_3\right)\right\|_2\le C\left(\Delta x\right)^3. \label{eq99}
	\end{equation}
	
	Since $\lvert\nabla_{\xi,\eta}Q^{\mathrm{exact}}\rvert = \Delta x/(2\varepsilon_{12})$, we may choose $B \in (\Delta x/(2\varepsilon_{12}), B_{\mathrm{crit}})$ and a sufficiently small radius $\rho > 0$ (independent of $\Delta x$) such that every polynomial in the closed $C^2(\widehat{S})$ ball of radius $\rho$ centered at $T_3$ satisfies the hypotheses of Lemma~\ref{lem1}. On the boundary of this ball,
	\begin{equation}
		\left\|\mathbf{R}\left(Q\right)\right\|_2\ge C_{\mathrm{stab}}^{-1}\rho-C\left(\Delta x\right)^3. \label{eq100}
	\end{equation}
	For sufficiently small $\Delta x$, this lower bound exceeds $\|\mathbf{R}(T_3)\|_2$. By compactness of the closed ball, a local minimizer $Q^*$ exists in its interior with $\|\mathbf{R}(Q^*)\|_2 \leq \|\mathbf{R}(T_3)\|_2$. Applying Eq.~(\ref{eq87}) yields
	\begin{equation}
		\left\|Q^{*}-T_3\right\|_{C^2\left(\widehat{S}\right)}
		\le C_{\mathrm{stab}}\left\|\mathbf{R}\left(Q^{*}\right)-\mathbf{R}\left(T_3\right)\right\|_2
		\le 2C_{\mathrm{stab}}\left\|\mathbf{R}\left(T_3\right)\right\|_2
		\le C\left(\Delta x\right)^3, \label{eq101}
	\end{equation}
	which establishes Eq.~(\ref{eq96}) via the triangle inequality.
	
	On a square grid, the cell-center normal and curvature formulas from Section~\ref{s3.5} become
	\begin{equation}
		\mathbf{n}_{12}=\dfrac{\left(c_{10},c_{01}\right)^{\mathrm{T}}}{\sqrt{c_{10}^2+c_{01}^2}},
		\qquad
		\kappa_{12}=\dfrac{1}{\Delta x}\,
		\dfrac{c_{20}c_{01}^2-2c_{01}c_{11}c_{10}+c_{02}c_{10}^2}
		{\left(c_{01}^{2}+c_{10}^{2}\right)^{3/2}}. \label{eq102}
	\end{equation}
	For the exact geometry, $c_{mn}$ are the dimensionless Taylor coefficients of $Q^{\mathrm{exact}}$ at $(0, 0)$. By Eq.~(\ref{eq96}), the reconstructed and exact first and second derivatives differ by $\mathcal{O}(\Delta x^3)$. Substituting these bounds into Eq.~(\ref{eq102}) yields the normal and curvature error estimates in Eq.~(\ref{eq97}).
\end{proof}

\begin{remark}
	Because the $C^2(\widehat{S})$ bound in Eq.~(\ref{eq96}) holds over the entire stencil $\widehat{S}$ containing the target cell, the curvature error $|\kappa_{12}^{\mathrm{num}}-\kappa_{12}^{\mathrm{exact}}|$ is $\mathcal{O}(\Delta x^2)$ uniformly throughout $\Omega$. Consequently, the cell-averaged curvature satisfies the same second-order error bound,
	\begin{equation}
		\left|\dfrac{1}{A_{\Omega}}\iint_{\Omega}\left(\kappa_{12}^{\mathrm{num}}-\kappa_{12}^{\mathrm{exact}}\right)\,\mathrm{d}A\right|
		\le \dfrac{1}{A_{\Omega}}\iint_{\Omega}\left|\kappa_{12}^{\mathrm{num}}-\kappa_{12}^{\mathrm{exact}}\right|\,\mathrm{d}A
		\le C\left(\Delta x\right)^2. \label{eq102.1}
	\end{equation}
\end{remark}

\subsection{Worst-case lower bound for cell-center curvature error}\label{appA.3}

On the class of interfaces with a uniform $C^4$ bound, any algorithm relying solely on cell-averaged volume fractions incurs a worst-case curvature error at the target cell center of at least $\Omega(\Delta x^2)$.

With the target cell centered at the origin, consider the two interface families
\begin{equation}
	\Gamma_{\pm}\colon y=g_{\pm}\left(x\right)
	=\pm a\left(\Delta x\right)^4
	\left[
	\cos\dfrac{2\pi x}{\Delta x}-\cos\dfrac{6\pi x}{\Delta x}
	\right],
	\qquad a>0, \label{eq103}
\end{equation}
where $a$ is independent of $\Delta x$. Because $g_{-}(x) = g_{+}(x + \Delta x/2)$, the two volume-fraction fields differ by a half-period translation. Since each grid cell spans one full period along $x$, both fields produce identical cell averages across the entire grid; consequently, any cell-average-based algorithm must return the same curvature estimate $\widehat{\kappa}$ for both interfaces.

At the origin, the exact curvatures are $\kappa_\pm(0) = -g_{\pm}''(0) = \mp 32\pi^2 a(\Delta x)^2$, whence
\begin{equation}
	\max_{\pm}\left|\widehat{\kappa}-\kappa_{\pm}\left(0\right)\right|
	\ge\dfrac{1}{2}\left|\kappa_{+}\left(0\right)-\kappa_{-}\left(0\right)\right|
	=32\pi^2 a\left(\Delta x\right)^2. \label{eq104}
\end{equation}
Together with Theorem~\ref{thm1}, this lower bound proves that second-order cell-center convergence is the optimal curvature convergence rate achievable from exact cell-averaged volume fractions on uniformly $C^4$ interfaces.


\bibliographystyle{cas-model2-names}

\bibliography{JCP}

\end{document}